\documentclass[numbers,nologo]{mhug}
\ifPDFTeX\fi
\makeatletter
\patchcmd{\maketitle}{\mhug@titlefont}{\mhug@titlefont\fontsize{15}{18}\selectfont}{}{\typeout{MHUGPATCH: title font patch failed}}
\makeatother

\usepackage{tcolorbox}
\tcbuselibrary{skins}
\usepackage{pifont}
\usepackage{graphicx}
\usepackage{xspace}
\usepackage{etoolbox}
\usepackage{adjustbox}   %
\usepackage[font=footnotesize,skip=3pt,subrefformat=parens]{subcaption}   %
\PassOptionsToPackage{hyphens}{url}

\newcommand{\parhead}[1]{\vspace{0.1em} \noindent\textbf{#1}}

\newcommand{\ours}{\texorpdfstring{\mbox{Horus}}{Horus}}   %
\newcommand{\supmat}{\textit{Supp.\ Mat.}\xspace}   %
\newcommand{\oursS}{\mbox{\ours-1024/8}}    %
\newcommand{\oursB}{\mbox{\ours-1024/16}}
\newcommand{\oursL}{\mbox{\ours-2048/8}}

\usepackage{colortbl}
\usepackage{multirow}
\usepackage{makecell}   %
\usepackage{placeins}   %

\AtEndPreamble{%
  \crefname{section}{Sec.}{Secs.}\Crefname{section}{Sec.}{Secs.}%
  \crefname{table}{Tab.}{Tabs.}\Crefname{table}{Tab.}{Tabs.}%
  \crefname{subsubappendix}{Sec.}{Secs.}%
  \crefname{appendix}{Sec.}{Secs.}%
  \crefname{subappendix}{Sec.}{Secs.}%
  \crefname{subtable}{Tab.}{Tabs.}%
  \crefname{subfigure}{Fig.}{Figs.}%
  \crefname{figure}{Fig.}{Figs.}%
  \crefname{equation}{Eq.}{Eqs.}%
}

\definecolor{tiedblue}{HTML}{C9D8EF}
\definecolor{seengray}{HTML}{E2E2DC}
\definecolor{archgray}{HTML}{EDEDED}
\definecolor{wrtrack}{HTML}{E6ECF5}
\definecolor{wrprior}{HTML}{B4C4E0}
\definecolor{wrours}{HTML}{5F84C2}
\definecolor{wrtint}{HTML}{FFF0D2}
\definecolor{oursblue}{HTML}{1B4B8C}
\definecolor{oursrow}{HTML}{EEF3FA}
\definecolor{venuegray}{HTML}{7A7A7A}

\setsecondlogo{\includegraphics[height=2.4em]{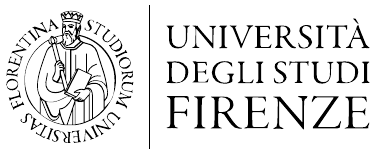}}
\addlogo{unitn-logo}   %

\title{\ours: A Foundation Model for MRI at Any Grain and Any Scale}

\author[1]{Francesco Correnti}
\author[1]{Vincenzo Yuto Civale}
\author[1]{Andrew D. Bagdanov}
\author[1]{Alberto Magi}
\author[1]{Pietro Pala}
\author[2]{Niccol\`o Biondi}
\affiliation[1]{University of Florence}
\affiliation[2]{University of Trento}

\abstract{\begingroup\renewenvironment{abstract}{}{}\begin{abstract}
Frozen MRI foundation models promise to serve tasks from whole-scan diagnosis to the segmentation of small
structures, yet current ones read anatomy at a scale fixed by the voxel grid and the network, not by the task.
They resample every scan to one grid or define tokens in voxels, so the size in millimeters of the region a token
covers (its grain) changes with the spacing; and they cannot afford to read a whole scan at the resolution that
small structures need.
In this paper we present {\bf \ours{}}, a family of MRI foundation models that reads a scan at a chosen grain: it divides the scan into cells of that size and turns each cell into one token.
Each cell is embedded by integrating one learned continuous kernel over its native voxels, so the same weights serve
every cell size and every spacing, without resampling.
Hybrid linear attention keeps the whole scan in context even when fine cells make it a long sequence of tokens, and
pretraining matches the embeddings of views read at different grains, so that the frozen features are informative at
each.
Since any set of cells can be read, the same frozen encoder can also look closer only where it
matters, at a fraction of the cost of reading the whole scan finely.
We pretrain \ours{} in three sizes on 977{,}613 public brain MRI volumes and compare it with eleven other MRI foundation
models on 33 brain and body tasks.
\ours{} has the highest win rates on both volume-level and dense tasks, on the brain and also on the body, which it
never saw in pretraining.
\end{abstract}\endgroup}

\date{\today}
\correspondence{\email{francesco.correnti@unifi.it}}
\metadata[Code]{\url{https://github.com/miccunifi/Horus}}
\metadata[Weights]{\url{https://huggingface.co/collections/MICC-UniFi/horus}}

\begin{document}

\maketitle

\section{Introduction}
\label{sec:intro}

\begin{figure}[!htbp]
\centering
\includegraphics[width=0.95\textwidth]{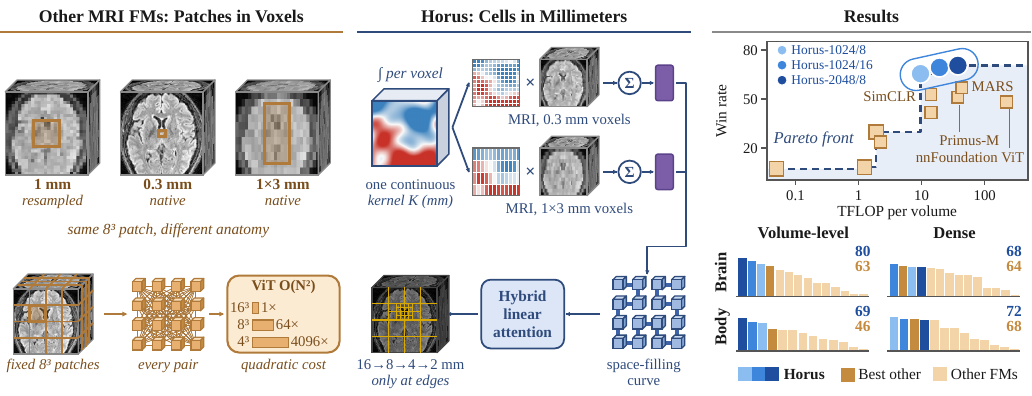}
\captionsetup{hypcap=false}
\captionof{figure}{\textbf{\ours{} reads an MRI scan at the grain each task needs.}
\emph{Left:} in other MRI foundation models (FMs), patches of a fixed number of voxels cover different anatomy at each spacing.
\emph{Center:} \ours{} embeds cells of 16 to 2\,mm with one kernel integrated over native voxels (0.3\,mm TOF,
$1{\times}3$\,mm FLAIR) and keeps the whole scan in context with hybrid linear attention.
\emph{Right:} pretrained on 977{,}613 public brain volumes and compared frozen with eleven MRI FMs on 33 tasks,
\oursS{}, \oursB{} and \oursL{} (light to dark) form the Pareto front of win rate and compute.
Below, win rates by task type and region: \ours{} against the other MRI FMs.}

\captionsetup{hypcap=true}
\label{fig:teaser}
\vspace{1em}
\end{figure}

Magnetic Resonance Imaging (MRI) serves tasks from whole-scan diagnosis to the segmentation of millimeter-scale
structures, each requiring expert labels on 3D volumes~\cite{tajbakhsh2020embracing}.
Foundation models (FMs) reduce this labeling cost: pretrained once on large collections of scans, they are reused across
tasks~\cite{ghamizi2025brain}, and when kept frozen, each new task trains only a small head on their features.
Current MRI
FMs~\cite{chen2019med3d,cox2024brainsegfounder,wald2025openmind,ulrichharsy2026nnfoundation,fomo2026challenge,tak2026generalizable},
however, read anatomy at a scale fixed by the voxel grid and the network, not by the task, which manifests in three limitations
(\cref{fig:teaser}, left).

(i)~\emph{Tokenization.} Encoders such as BrainIAC~\cite{tak2026generalizable} resample every scan to a fixed grid,
which can discard sub-millimeter detail or interpolate between thick slices~\cite{billot2023synthseg};
nnFoundation~\cite{ulrichharsy2026nnfoundation} keeps native spacings and LAD~\cite{liu2026lad} learns an
anisotropic scaling, but both still define patches in voxels, so the size in millimeters of the region a token covers
(its grain) changes with the spacing.
(ii)~\emph{Architecture.} Convolutional encoders such as ResEnc-L~\cite{wald2025revisiting} see the whole volume
only through many stacked local operations; transformers such as Primus~\cite{wald2026primus} see it at once, but
the quadratic cost of attention makes reading a whole volume at high resolution expensive.
(iii)~\emph{Pretraining objectives.} Masked reconstruction~\cite{he2022masked} predicts voxel intensities, a target
that depends on the spacing; contrastive and self-distillation
objectives~\cite{chen2020simple,kaczmarek2025,grill2020bootstrap} compare embeddings instead, but one per view and at
a single grain.
This leaves a central question open: \emph{how can one frozen encoder read a whole scan coarsely and a small
structure finely, whatever the spacing?}

In this paper, we propose {\bf \ours{}}, a family of MRI FMs whose grain is chosen when a scan is read, not fixed by
the network: \ours{} divides the scan into cells of the chosen size, from 16 to 2\,mm, and turns each cell into one
token (\cref{fig:teaser}, center).
It addresses the three limits in turn.
(i)~\emph{Tokenization.}
This needs a token defined in millimeters, since a cell of a given size holds a different number of voxels at every
spacing.
Building on continuous kernels~\cite{romero2021ckconv}, \ours{} learns one kernel in millimeters and integrates it
over the native voxels of each cell, so the same weights embed any cell size at any spacing, without resampling.
(ii)~\emph{Architecture.}
Once cells of any size can be embedded, a whole scan read in fine cells becomes a long sequence of tokens (262{,}144
at 4\,mm), which full attention processes at a quadratic cost.
\ours{} therefore uses hybrid linear attention~\cite{kimi2025linear}: linear-cost recurrent layers (Gated
DeltaNet-2~\cite{hatamizadeh2026gated}) scan the cells along a space-filling curve~\cite{sagan1994space},
which keeps anatomical neighbors close, and interleaved full-attention layers connect distant cells.
(iii)~\emph{Pretraining objectives.}
With the whole scan in context at any cell size, the frozen features should be informative for coarse and fine cells
alike.
\ours{} therefore leverages LeJEPA~\cite{balestriero2025lejepa} across grains: it matches the embeddings of
corresponding regions, from small cubes of cells to the whole scan and its imaging session, in views read with
different cell sizes.
Unlike voxel intensities, these embeddings have the same dimensionality at any cell size and spacing.
{Together, the three choices also make the reading selective: since any set of cells can be read, segmenting a small structure, such as blood vessels or a few localized lesions, does not require reading the whole scan at 2\,mm: \ours{} reads it coarsely, then
re-reads at 4 and 2\,mm only the cells where the coarse segmentation finds the structure or is unsure, with the same
frozen encoder (\cref{sec:selective}).
We pretrain \ours{} on 977{,}613 brain MRI volumes, all from public sources, in a deep and a wide size and a smaller
one cut from the deep, named by width and number of blocks: \oursB{}, \oursL{} and \oursS{}.}
We compare the frozen encoders with eleven other MRI FMs on 33 tasks from 20 datasets, 22 on the brain and 11 on the
body: 19 volume-level tasks (one prediction per scan) and 14 dense ones, mostly segmentation (\cref{fig:teaser}, right).

The main contributions of this work are:
\begin{itemize}
  \item We treat the grain at which a frozen MRI encoder reads anatomy as a choice made when a scan is read, not as a
  property fixed by its voxel grid and network.
  \item We present \ours{}, a family of MRI FMs built around this choice: its kernel embedding tokenizes cells of any
  size at any spacing, hybrid linear attention keeps the whole scan in context even in fine cells, and multi-grain
  pretraining makes its frozen features informative at each grain{, so that the same frozen encoder can
re-read at fine grains only the cells that need them}.
  \item \ours{} has the highest win rates on both volume-level and dense tasks, on the brain and also on the body, which
  it never saw in pretraining.
\end{itemize}

\section{Related Work}
\label{sec:related}

\parhead{MRI foundation models and their objectives.}
MedicalNet~\cite{chen2019med3d} learns from segmentation labels and BrainFM~\cite{liu2025brainfm} from synthetic
images and real-image mix-up.
Masked reconstruction~\cite{he2022masked} pretrains the FOMO26 challenge baseline~\cite{fomo2026challenge} and both
nnFoundation encoders~\cite{ulrichharsy2026nnfoundation}.
On public brain MRI, OpenMind~\cite{wald2025openmind} compares it with contrastive learning~\cite{chen2020simple}, the
objective of BrainIAC~\cite{tak2026generalizable}.
BrainSegFounder~\cite{cox2024brainsegfounder} combines several pretext tasks, and MARS~\cite{qiu2026mars} adds
cross-sequence translation and contrastive learning to masked reconstruction.
Joint-embedding objectives compare embeddings, not voxels: DINO~\cite{caron2021emerging} aligns local with
global views through a momentum teacher, \mbox{I-JEPA}~\cite{assran2023self} predicts a momentum teacher's embeddings
of masked targets, and COJEPA~\cite{mager2026cojepa} and NeuroVFM~\cite{kondepudi2026neurovfm} bring this predictive
objective to 3D, the latter on clinical MRI and CT scans.
LeJEPA~\cite{balestriero2025lejepa} drops the teacher and prevents collapse with SIGReg, which pulls the embeddings
toward an isotropic Gaussian.
In all these models the input grid fixes the scale at which a scan is read, and the loss is computed at that one
scale.
\ours{} changes the tokenizer and the objective: it chooses the grain at reading time, and applies LeJEPA to
views read at different grains, aligned at several levels, from a cube of cells to the imaging session.

\parhead{Voxel spacing and grain.}
SynthSeg~\cite{billot2023synthseg} trains with augmentation across acquisitions and resamples scans to a fixed grid for
inference.
nnFoundation keeps native spacings during pretraining but defines patches in voxels, so a patch covers a different
extent in millimeters at each spacing.
COJEPA encodes positions in world coordinates and LAD~\cite{liu2026lad} learns an anisotropic scaling, which also
modulates the features.
FlexiBrain~\cite{wang2026flexibrain} sets patch sizes in millimeters and resizes the patches of native-space
functional MRI, and FlexiViT~\cite{beyer2023flexivit} trains one ViT at several patch sizes by resizing its
patch-embedding weights.
In all these designs the convolution kernels of a CNN and the patches of a transformer are defined in voxels, so
changing their extent in millimeters means resampling the scan, the patches or the patch-embedding weights.
\ours{} changes the tokenizer: building on continuous kernels~\cite{romero2021ckconv}, it integrates one kernel in
millimeters over the native voxels of each cell, so the same weights handle any scan spacing and grain.

\parhead{Hybrid linear attention.}
Reading a whole scan densely at a fine grain gives a long sequence of tokens: 262{,}144 cells at 4\,mm.
Transformer MRI encoders such as Primus~\cite{wald2026primus} use full attention, whose cost is quadratic in the
number of tokens, and the MRI encoders we compare read a scan in crops of $96^3$ to $192^3$ voxels, mostly stitched by
a sliding window, or resize it to a fixed grid (\supmat).
Recurrent layers have a cost linear in the number of tokens: BrainNext~\cite{mazher2026brainnext} pretrains an xLSTM
backbone on brain MRI, and SegMamba~\cite{xing2024segmamba} segments 3D medical images with Mamba.
Their fixed-size state, however, has to carry the context of the whole sequence.
\ours{} instead combines the two, as hybrid language models do~\cite{kimi2025linear}: it interleaves
linear-attention layers~\cite{hatamizadeh2026gated}, which keep most of the cost linear, with a few full-attention
layers, which connect distant cells directly.
Since linear-attention layers read the cells as a 1D sequence, \ours{} orders them along space-filling
curves~\cite{sagan1994space}, which keep neighboring cells close in the sequence.

\section{Method}
  \label{sec:method}

\begin{figure*}[!htbp]
\centering
\includegraphics[width=0.95\textwidth]{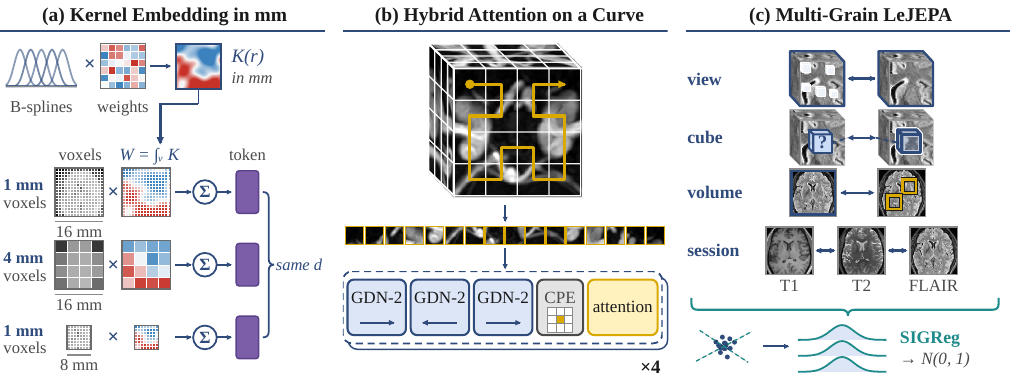}
\caption{\textbf{\ours{} reads a scan at any grain with the same weights.}
\textbf{(a)} A B-spline kernel $K(\mathbf{r})$ in millimeters is integrated over each native voxel, $W=\int_v K$, so
the same $K$ embeds a 16\,mm cell at 1 or 4\,mm spacing, or an 8\,mm cell.
\textbf{(b)} Tokens along a space-filling curve~\cite{sagan1994space} pass through GDN-2
layers~\cite{hatamizadeh2026gated} in alternating directions, with a full-attention layer after every three (every one
in \oursL{}), each preceded by a conditional positional encoding~\cite{chu2023conditional}.
\textbf{(c)} Multi-grain LeJEPA~\cite{balestriero2025lejepa} matches embeddings of views, cubes of $2^3$ or $4^3$
cells, volumes (local views at every grain with global views at 16\,mm) and sessions; SIGReg keeps each level Gaussian
along random projections.}

\label{fig:method}
\end{figure*}

\ours{} reads a scan at a chosen grain $c$, the side in millimeters of the cells that become tokens: it divides the
scan into cubic cells of side $c$\,mm and turns each cell into one token (\cref{fig:method}).

The grain is a physical size, independent of the voxel spacing: on a 1\,mm isotropic scan, a 4\,mm cell holds $4^3$
native voxels.
We use grains of 16, 8, 4 and 2\,mm.
Coarse grains give whole-scan context in few tokens; fine grains resolve small structures but give many more tokens.
Choosing the grain when the scan is read sets three requirements.
The embedding has to accept cells that hold different numbers of voxels at different spacings: \ours{} learns one
continuous kernel in millimeters and integrates it over each native voxel, without resampling
(\cref{sec:embed}, \cref{fig:method}a).
The encoder has to afford the long sequences of fine grains: linear-cost recurrent layers scan the cells along
space-filling curves, which keep neighboring cells close, and interleaved full-attention layers connect distant cells
(\cref{sec:arch}, \cref{fig:method}b).
The features have to be informative at every grain: multi-grain LeJEPA~\cite{balestriero2025lejepa} pretraining
matches embeddings across grains, from small cubes of cells to whole scans and imaging sessions
(\cref{sec:pretrain}, \cref{fig:method}c).

\subsection{Kernel embedding in millimeters}
\label{sec:embed}

An MRI voxel records the average signal over its extent, not the signal at one point, and does not reveal how the
signal varies inside it.
We therefore treat the signal as constant inside each voxel and integrate a learned kernel over the voxel, so that
the token accounts for the size and position of every voxel.
Let $\mathbf{K}(\mathbf r)$ be a continuous kernel with $d$ output channels, where $d$ is the encoder width and
$\mathbf r$ the position in millimeters relative to the cell.
The token $\mathcal{T}(Q)$ of a cell $Q$ of nominal side $c$\,mm weights the intensity of each voxel by the integral of
the kernel over that voxel:
\begin{equation}
  \mathcal{T}(Q)
  = \mathbf b
  + \frac{1}{c^{3}}
  \sum_{v\in Q}
  \int_{v} x_v\,\mathbf{K}(\mathbf r)\,d\mathbf r,
  \label{eq:embed}
\end{equation}
where $x_v$ is the intensity of voxel $v$, $\mathbf b$ a learned bias, and $c^3$ the nominal cell volume.

The kernel must be defined at every point in millimeters, not on a voxel grid, so that voxels of any spacing can
be integrated against it.
Continuous kernel convolutions~\cite{romero2021ckconv} provide such a kernel: they describe a convolutional kernel as a
function of the relative position, learned by a small network; unlike a grid of weights, it can be evaluated at any
resolution.
We build on this idea and parameterize each channel of $\mathbf K$ as a learned combination of cubic B-splines, 16 per
axis, spanning the cell.
The same coefficients then embed a 2\,mm cell and
a 16\,mm one, and multi-grain pretraining (\cref{sec:pretrain}) makes them useful at both.

A cell holds whole native voxels, which are never split or resampled: along an axis of spacing $s$, it holds
$k=\max(1,\mathrm{round}(c/s))$ voxels, so its extent is $ks$\,mm, while the normalization keeps the nominal $c^3$.
Integrating the kernel over these voxels gives a differentiable weight matrix $\mathbf W$ for each cell size and
spacing.
Tokenization then reduces to a product between the flattened intensities of a cell and $\mathbf W$, as in a standard
patch embedding.

\subsection{Hybrid Linear Attention along Space-Filling Curves}
\label{sec:arch}

At fine grains, a whole scan becomes a long sequence of tokens.
The cost of full attention grows quadratically with the sequence length, so using it in every layer is costly.
\ours{} therefore uses hybrid linear attention~\cite{kimi2025linear}: most layers are linear-attention layers, whose
cost grows linearly with the sequence length, and a few interleaved full-attention layers connect distant cells
directly.
The linear-attention layers are Gated DeltaNet-2 (GDN-2) layers~\cite{hatamizadeh2026gated}.
A GDN-2 layer scans the tokens in order and keeps the context seen so far in a fixed-size state, which it updates at
each token with gated erase and write operations.
Successive GDN-2 layers scan in opposite directions, so every token receives context from both ends.
Since these layers read the cells as a 1D sequence, \ours{} orders them along space-filling
curves~\cite{sagan1994space}, which keep many neighboring cells close and let local anatomy propagate through the
state updates.
Each view samples an ordering from raster, Morton, and Hilbert curves, after applying one of the 48 symmetries of the cube, so that
the features do not depend on one order (\supmat).
No 1D order keeps every 3D neighbor adjacent, so a depthwise $3\times3\times3$ convolution over the cell grid precedes
each attention layer; it acts as a conditional positional encoding~\cite{chu2023conditional}, and \ours{} needs no
absolute position embedding.
{To compare a deep and a wide encoder, \ours{} comes in sizes named by width and number of blocks:
\oursB{} (238M parameters) has 16 blocks with one full-attention block in four, and \oursL{} (464M) has 8 blocks,
twice as wide, with one in two; both are trained from scratch.
\oursS{} (121M), a cheaper sibling, is the first 8 blocks of the trained \oursB{}, retrained for
2{,}600 training iterations (\supmat).}

\subsection{Multi-grain LeJEPA pretraining}
\label{sec:pretrain}

Coarse features should capture the anatomy of the whole scan, and fine features the local detail of small structures.
To learn both in one encoder, \ours{} leverages LeJEPA~\cite{balestriero2025lejepa}, which aligns the embeddings of
several views of an image and prevents their collapse with SIGReg, across views read at different grains and at
several spatial levels.

\parhead{Views.}
As in LeJEPA, each scan provides two global boxes, here covering most of its foreground, and six local boxes, here
of 3 to 8 cells per side.
Each box generates two views that differ in box jitter, space-filling curve, cube symmetry, and intensity and
resampling augmentations.
One of the two views is also masked, so that the encoder has to infer hidden anatomy from its context: aligned cubes
of one or two cells per side, covering 20--50\% of the foreground cells in expectation, enter as a learned mask token.
Global views are read at 16\,mm, where a whole scan is a short sequence; local views are read at the grain of the
current training iteration, which cycles among 16, 8, 4 and 2\,mm.
Since fine grains give long sequences, they enter only late in training, as in the high-resolution phase of
DINOv2~\cite{oquab2024dinov2} and DINOv3~\cite{simeoni2025dinov3} (\supmat).

\parhead{Levels and objective.}
Embeddings are aligned at four complementary levels, each
encouraging a different property of the representation.
The \emph{view} level aligns the two views of a box,
encouraging invariance to augmentations.
The \emph{cube} level aligns the same region of
$2\times2\times2$ or $4\times4\times4$ cells in the masked
and the unmasked view.
Only regions with foreground in both views and with all
their foreground cells masked contribute, encouraging
the encoder to infer local anatomy from the surrounding
context, as in I-JEPA~\cite{assran2023self} but without
a predictor network.
The \emph{volume} level uses the LeJEPA objective:
it aligns every view, local or global, with the mean
embedding of the scan's global views; since local views
are also read at finer grains, this encourages consistent
representations across grains, anchored to the whole
scan read at 16\,mm.
The \emph{session} level aligns the scans of one imaging
session, encouraging the encoder to capture shared
anatomy despite differences in MRI contrast.

At each level, the tokens of the foreground cells of a
region are averaged and passed through that level's
projection head.
The loss of each level $\ell$ has two terms: an invariance term $\mathcal I_\ell$, the mean squared distance between
paired embeddings, which pulls them together, and SIGReg $\mathcal S_\ell$, which pushes their distribution over the
batch toward an isotropic Gaussian and prevents collapse.
The total loss balances the two terms with $\lambda$ and the levels with weights $w_\ell$:
\begin{equation}
\mathcal L =
\sum_\ell w_\ell
\big[(1-\lambda)\,\mathcal I_\ell
+\lambda\,\mathcal S_\ell\big],
\qquad
\sum_\ell w_\ell=1.
\label{eq:loss}
\end{equation}
The levels compare regions of different size, from cubes of a few cells to whole scans and sessions, and all of them
train the same encoder; $w_\ell$ thus sets how much each level contributes to the gradient of the shared encoder.
We use one weight for the two cube levels and one for the view, volume and session levels.
Their ratio and $\lambda$ interact with the masking and the augmentations, so we chose them jointly by a random search
(\supmat): $w_\ell=0.26$ for each cube level, $0.16$ for each of the other three, and $\lambda=0.076$.

{
\subsection{Reading fine cells only where needed}
\label{sec:selective}
Small structures, such as vessels or a few lesions, need fine grains, but a whole scan read finely is a long sequence:
going from 4 to 2\,mm cells multiplies the number of tokens by eight, and most of them cover regions without the
target.
\ours{} can instead read only part of the scan finely, because neither the kernel nor the encoder needs the whole scan
at one grain: the kernel embeds each cell from its own native voxels (\cref{sec:embed}), and any set of cells, ordered
along a space-filling curve, forms an input, as the local views of pretraining already do
(\cref{sec:arch,sec:pretrain}).
\ours{} first reads the whole scan at 16 and 8\,mm, a short sequence that keeps the whole anatomy in context.
It then splits each selected 8\,mm cell into the eight 4\,mm cells it contains and re-reads them, each run together
with the cells just before and after it on the curve, so that every fine cell keeps its local context; the same step
can go on from 4 to 2\,mm.
Every 4\,mm cell that is not re-read takes the token of the 8\,mm cell that contains it, so the features still cover
the whole scan at every grain, and the frozen encoder and task head are used unchanged (\supmat).
The regions to re-read can come from a coarse prediction, where it finds the target or is uncertain
(\cref{sec:results}), from a region of interest, or from an anatomical prior.
}

\section{Experiments}

\subsection{Protocol}
\label{sec:protocol}

\begin{figure*}[!htbp]
\centering
\includegraphics[width=0.95\linewidth]{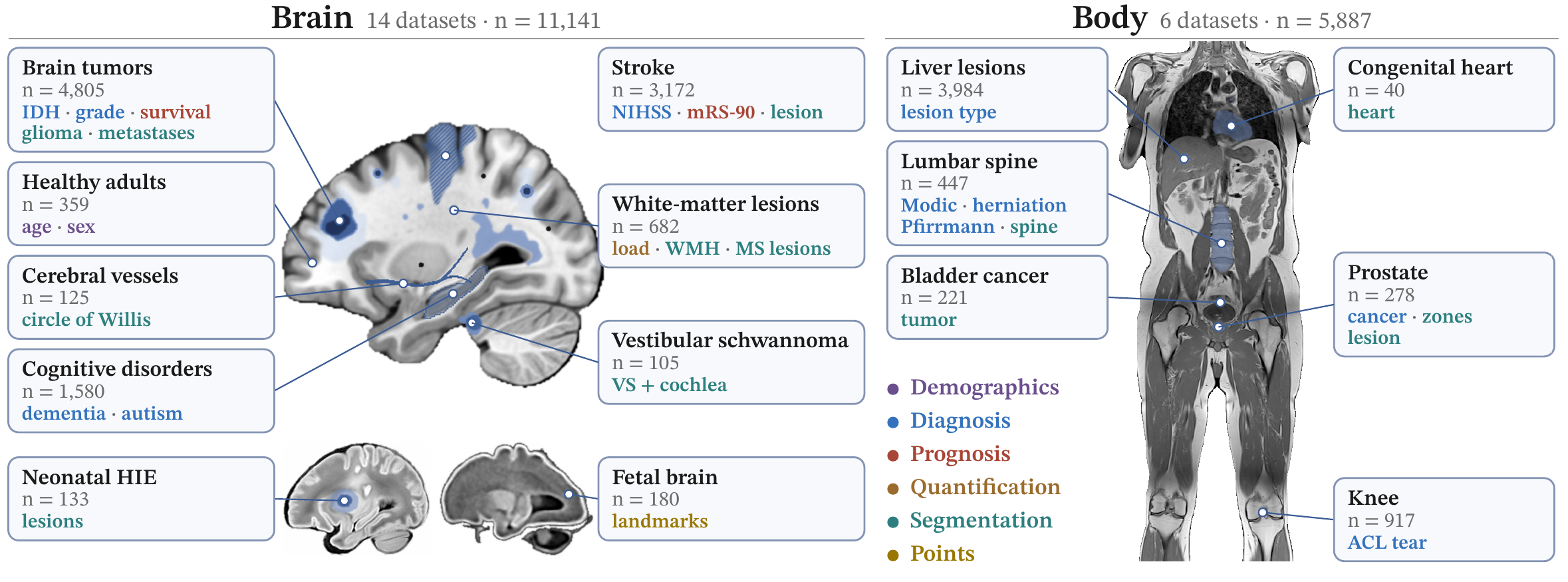}
\caption{\textbf{Benchmark: 17{,}028 volumes of 7{,}530 subjects.}
Each tag is one condition, with its number of volumes ($n$) and its tasks colored by family; lines point to the region
on the ICBM 2009b template~\cite{fonov2011unbiased} or a whole body scan,
with lesions and targets drawn for illustration.
Quantification: lesion load; Points: fetal landmarks.
Details: \supmat}
\label{fig:bench}
\end{figure*}

\parhead{Data.}
\label{sec:data}
We pretrain on 977{,}613 brain MRI volumes of 136{,}864 subjects from five public sources
(\cref{tab:pretrain}), read at native spacings whose coarsest axis has a median of 1.8\,mm and a 99th
percentile of 6.8\,mm.
MR-RATE, from one hospital, holds 72\% of the volumes; it and FOMO300K are gated and non-commercial.
The benchmark (\cref{fig:bench}) has 33 volume-level or dense tasks: 22 on 14 brain datasets~\cite{souza2018cc359,marcus2007oasis1,marcus2010oasis2,dimartino2014abide,calabrese2022ucsfpdgm,calabrese2022ucsfpdgmdata,bakas2022upenngbm,bakas2021upenngbmdata,rudie2024ucsfbmsr,shapey2021vestibular,dorent2023crossmoda,absher2024soop,kuijf2019wmh,guarnera2025mslesseg,yang2026topcow,gong2025lfc,bao2025bonbid}
and 11 on 6 body datasets~\cite{vandergraaf2024spider,stajduhar2017kneemri,adams2022prostate158data,adams2022prostate158,cao2024fedbca,lou2025sdrformer,pace2024hvsmr};
\supmat gives the sequences, subjects, spacing and target of each task.
Five stratified subject-level splits (70/10/20\%) divide each dataset, except four whose official test set stays fixed.
Every benchmark subject is removed from the pool, FOMO300K's copies included, matched by identifier and by image
(\supmat); five datasets may be in other models' pretraining, and those scores are grayed but
still ranked.

\begin{table}[!htbp]
\centering
\footnotesize
\setlength{\tabcolsep}{2pt}
\caption{\textbf{Pretraining pool}, brain only. Sequences: those in each source, most frequent first; MRA:
angiography; qMRI: quantitative maps (volumes per sequence and removals: \supmat).}
\begin{adjustbox}{max width=\linewidth}
\begin{tabular}{@{}lrr>{\raggedright\arraybackslash}p{0.43\columnwidth}@{}}
\toprule
Source & Volumes & Subjects & Sequences \\
\midrule
MR-RATE~\cite{forithmus2026mrrate} & 704{,}886 & 83{,}393 & {\scriptsize T1w, T2w, FLAIR, SWI, MRA} \\
FOMO300K~\cite{cerri2026large} & 271{,}752 & 52{,}728 & {\scriptsize DWI, T1w, T2w, FLAIR, T1c, T2*w, MP2RAGE, ASL, PDw, SWI, MRA, qMRI, ADC} \\
SALD~\cite{wei2018sald} & 494 & 494 & {\scriptsize T1w} \\
PETfrog~\cite{luna2020petfrog} & 254 & 149 & {\scriptsize T1w} \\
CoRR~\cite{zuo2014corr} & 227 & 100 & {\scriptsize T1w} \\
\midrule
Total & 977{,}613 & 136{,}864 & \\
\bottomrule
\end{tabular}
\end{adjustbox}

\label{tab:pretrain}
\end{table}

\parhead{Encoders.}
We compare \ours{} with eleven other MRI foundation models: ResEnc-L~\cite{wald2025revisiting} (MAE and SimCLR) and
Primus-M~\cite{wald2026primus} (MAE) of OpenMind~\cite{wald2025openmind}; the CNN and the
ViT of nnFoundation~\cite{ulrichharsy2026nnfoundation}; FOMO26~\cite{fomo2026challenge}; MedicalNet
ResNet-50~\cite{chen2019med3d}; BrainIAC~\cite{tak2026generalizable}; MARS~\cite{qiu2026mars}; and
BrainSegFounder~\cite{cox2024brainsegfounder} pretrained on UK Biobank~\cite{sudlow2015ukbiobank} and on ATLAS
v2.0~\cite{liew2022atlas}.
Each runs from its official code and weights, with the preprocessing of its repository, resampling included.
BrainFM~\cite{liu2025brainfm} is left out because its official pipeline fails on 133 large brain volumes of the
benchmark, and
BrainNext~\cite{mazher2026brainnext}, COJEPA~\cite{mager2026cojepa} and LAD~\cite{liu2026lad} have no released
weights that we could find.

\parhead{Volume-level tasks.}
These tasks need one vector per scan, so the feature maps of each encoder at several depths, and its global embedding
if any, are summarized by their mean, standard deviation and covariance.
A linear and an MLP head are fitted on each summary with L-BFGS~\cite{liu1989limited}.
The summary, the head and the L2 weight are chosen together on the validation split, by the same rule for every
encoder, and evaluated once on test.
We report the mean over the five splits; the maps read from each encoder, its preprocessing and the heads are in
\supmat

\parhead{Dense tasks.}
To compare the features and not the decoders, the same light probe, in the style of
Probe3D~\cite{elbanani2024probing}, reads only frozen feature maps: each is normalized and projected, then all are
resampled to a 2\,mm grid and summed, and a convolutional or linear head predicts classes at annotated voxels.
The head and input maps are chosen on validation for each encoder; every head trains on the same crops in
the same order, and the best-validation checkpoint is tested once on the first split
(\supmat).

\parhead{Win rate.}
Tasks differ in metric and difficulty, so we rank encoders by win rate, as in HELM~\cite{liang2023holistic}: the share of encoders
beaten lies between 0 and 1 whatever the metric, so every task weighs the same.
On each task, an encoder beats another when its score is better by more than one standard error of the difference, so
differences within a task's noise are ties, as in the significance rankings of
challenges~\cite{wiesenfarth2021methods}; its win rate is the share of the other encoders it beats, averaged over a
domain's tasks (\supmat).

\subsection{Comparison with other foundation models}
\label{sec:results}

\parhead{How strong is \ours{} on volume-level tasks?}
The strongest on both domains: its three sizes have the top three win rates and even \oursS{} beats every other
encoder (\cref{tab:volume}); the order holds at 0 and 2 standard errors and under dataset resampling (\supmat).
On the brain, a size of \ours{} is within one standard error of the best in every column except mRS-90, with the
largest margin on WHO grade (56 against MARS's 49); on the body, unseen in pretraining, it trails only on prostate
cancer.
With frozen encoders and shallow heads, margins come from the features.

\begin{table*}[!htbp]
\centering
\scriptsize
\renewcommand{\arraystretch}{0.95}
\setlength{\tabcolsep}{0.45pt}
\caption{\textbf{Volume-level tasks}, frozen encoders. Scores $\times100$ unless marked $\downarrow$. \textbf{Bold}: best, \underline{underlined}: second best; \colorbox{tiedblue}{blue}: within one standard error of the best; \colorbox{seengray}{gray}: test subjects seen in the encoder's pretraining; --: not run. Win rate: share of the other encoders beaten by more than one standard error, averaged over the columns of each domain. $^\ast$Pretraining included body scans. $^\dagger$The first 8 blocks of \oursB, briefly retrained. BSF: BrainSegFounder. Dataset and task abbreviations: \supmat}
\label{tab:volume}
\begin{adjustbox}{max width=\linewidth}
\begin{tabular}{@{}lrccccccccccccccccccc@{\hspace{5pt}}cc@{}}
\toprule
 & & \multicolumn{13}{c}{Brain} & \multicolumn{6}{c}{Body} & \multicolumn{2}{>{\columncolor{wrtint}}c}{\textbf{Win rate}} \\
\cmidrule(lr){3-15}\cmidrule(lr){16-21}\cmidrule(l){22-23}
 & & \multicolumn{2}{c}{\makecell[c]{\tiny CC359\\[-2pt]\tiny\cite{souza2018cc359}}} & \makecell[c]{\tiny ABIDE-I\\[-2pt]\tiny\cite{dimartino2014abide}} & \makecell[c]{\tiny OASIS-1\\[-2pt]\tiny\cite{marcus2007oasis1}} & \makecell[c]{\tiny OASIS-2\\[-2pt]\tiny\cite{marcus2010oasis2}} & \multicolumn{3}{c}{\makecell[c]{\tiny UCSF-PDGM\\[-2pt]\tiny\cite{calabrese2022ucsfpdgm,calabrese2022ucsfpdgmdata}}} & \makecell[c]{\tiny UPENN\\[-2pt]\tiny\cite{bakas2022upenngbm,bakas2021upenngbmdata}} & \multicolumn{2}{c}{\makecell[c]{\tiny SOOP\\[-2pt]\tiny\cite{absher2024soop}}} & \makecell[c]{\tiny MSLesSeg\\[-2pt]\tiny\cite{guarnera2025mslesseg}} & \makecell[c]{\tiny WMH17\\[-2pt]\tiny\cite{kuijf2019wmh}} & \multicolumn{3}{c}{\makecell[c]{\tiny SPIDER\\[-2pt]\tiny\cite{vandergraaf2024spider}}} & \makecell[c]{\tiny KneeMRI\\[-2pt]\tiny\cite{stajduhar2017kneemri}} & \makecell[c]{\tiny Pros.158\\[-2pt]\tiny\cite{adams2022prostate158data,adams2022prostate158}} & \makecell[c]{\tiny LLD-MMRI\\[-2pt]\tiny\cite{lou2025sdrformer}} & & \\
\cmidrule(lr){3-4}\cmidrule(lr){8-10}\cmidrule(lr){12-13}\cmidrule(lr){16-18}
Encoder & Param. & Age$\downarrow$ & Sex & Autism & Dem. & Dem. & IDH & Grade & Surv. & Surv. & NIHSS$\downarrow$ & mRS & Load$\downarrow$ & Load$\downarrow$ & Modic & Hern. & Pfirr. & ACL & PCa & Lesion & \textbf{brain} & \textbf{body} \\
\midrule
\multicolumn{2}{@{}l}{\textsc{CNN}} &  &  &  &  &  &  &  &  &  &  &  &  &  &  &  &  &  &  &  & &  \\
\cmidrule(r){1-2}
\hspace{3pt}MedicalNet$^\ast$ {\color{venuegray}\tiny arXiv'19} & 46\,M & 5.3 & 96 & 64 & 83 & 63 & 74 & 30 & 56 & \cellcolor{seengray}56 & 5.9 & 28 & 5.4 & 13.0 & 62 & 48 & 19 & 31 & 69 & 30 & \cellcolor{wrtint}28 & \cellcolor{wrtint}31 \\
\hspace{3pt}nnFoundation CNN$^\ast$ {\color{venuegray}\tiny arXiv'26} & 90\,M & 5.8 & 91 & 58 & 69 & 55 & 74 & 23 & 60 & \cellcolor{seengray}56 & \cellcolor{seengray}6.2 & \cellcolor{seengray}17 & 9.1 & 13.9 & 65 & 48 & 6 & 12 & 58 & 32 & \cellcolor{wrtint}11 & \cellcolor{wrtint}19 \\
\hspace{3pt}OpenMind SimCLR {\color{venuegray}\tiny ICCV'25} & 90\,M & 4.8 & 97 & 68 & 88 & 66 & 80 & 41 & 66 & 61 & \cellcolor{seengray}5.7 & \cellcolor{seengray}36 & 5.4 & 12.4 & 63 & \cellcolor{tiedblue}54 & 13 & \cellcolor{tiedblue}\underline{37} & 67 & 33 & \cellcolor{wrtint}51 & \cellcolor{wrtint}44 \\
\hspace{3pt}OpenMind MAE {\color{venuegray}\tiny ICCV'25} & 90\,M & 5.0 & 98 & 63 & 84 & 66 & 77 & 39 & 62 & 59 & \cellcolor{seengray}5.9 & \cellcolor{seengray}30 & 6.1 & 11.8 & 60 & 40 & 18 & 24 & 61 & 34 & \cellcolor{wrtint}39 & \cellcolor{wrtint}25 \\
\hspace{3pt}FOMO26 {\color{venuegray}\tiny MICCAI'26} & 90\,M & 5.1 & 95 & \cellcolor{seengray}62 & \cellcolor{seengray}67 & \cellcolor{seengray}64 & 79 & 26 & 62 & \cellcolor{seengray}59 & \cellcolor{seengray}6.2 & \cellcolor{seengray}17 & 6.0 & 12.4 & 62 & 52 & 14 & 21 & 64 & 31 & \cellcolor{wrtint}28 & \cellcolor{wrtint}22 \\
\addlinespace[3pt]
\multicolumn{2}{@{}l}{\textsc{Swin transformer}} &  &  &  &  &  &  &  &  &  &  &  &  &  &  &  &  &  &  &  & &  \\
\cmidrule(r){1-2}
\hspace{3pt}BSF-UKB {\color{venuegray}\tiny MedIA'24} & 8\,M & 5.4 & 90 & 58 & 70 & 58 & 59 & 10 & 56 & 52 & 6.4 & 6 & 7.0 & 15.3 & 56 & 50 & 10 & 9 & 47 & 28 & \cellcolor{wrtint}5 & \cellcolor{wrtint}7 \\
\hspace{3pt}BSF-ATLAS {\color{venuegray}\tiny MedIA'24} & 8\,M & 5.9 & 83 & 60 & 46 & 59 & 60 & 2 & 57 & 54 & 6.4 & 7 & 6.8 & 14.0 & 54 & 46 & 10 & 7 & 52 & 25 & \cellcolor{wrtint}4 & \cellcolor{wrtint}3 \\
\hspace{3pt}MARS$^\ast$ {\color{venuegray}\tiny Nat.\,BME'26} & 19\,M & 5.9 & 95 & 65 & \cellcolor{seengray}72 & \cellcolor{seengray}64 & \cellcolor{tiedblue}\underline{85} & 49 & \underline{67} & 61 & 5.7 & 36 & \cellcolor{tiedblue}\underline{4.0} & 13.1 & 56 & 47 & 22 & 25 & \cellcolor{tiedblue}\textbf{75} & \cellcolor{tiedblue}38 & \cellcolor{wrtint}45 & \cellcolor{wrtint}44 \\
\addlinespace[3pt]
\multicolumn{2}{@{}l}{\textsc{ViT}} &  &  &  &  &  &  &  &  &  &  &  &  &  &  &  &  &  &  &  & &  \\
\cmidrule(r){1-2}
\hspace{3pt}BrainIAC {\color{venuegray}\tiny Nat.\,Neuro.'26} & 88\,M & 5.8 & 78 & \cellcolor{seengray}57 & 85 & \cellcolor{seengray}59 & 67 & 22 & 60 & 56 & \cellcolor{seengray}6.1 & \cellcolor{seengray}28 & 6.7 & \cellcolor{tiedblue}\textbf{10.4} & -- & -- & -- & -- & -- & -- & \cellcolor{wrtint}20 & \cellcolor{wrtint}-- \\
\hspace{3pt}OpenMind Primus-M {\color{venuegray}\tiny ICCV'25} & 151\,M & 4.6 & \underline{99} & 68 & \cellcolor{tiedblue}\textbf{92} & \underline{71} & 81 & 47 & 65 & \cellcolor{tiedblue}\underline{62} & \cellcolor{seengray}\textbf{5.5} & \cellcolor{seengray}\underline{42} & 7.1 & 14.2 & 58 & 40 & \cellcolor{tiedblue}24 & \cellcolor{tiedblue}\textbf{38} & 72 & 36 & \cellcolor{wrtint}63 & \cellcolor{wrtint}46 \\
\hspace{3pt}nnFoundation ViT$^\ast$ {\color{venuegray}\tiny arXiv'26} & 551\,M & \cellcolor{tiedblue}\underline{4.2} & \cellcolor{tiedblue}\textbf{99} & 67 & 87 & 63 & 82 & 46 & 64 & \cellcolor{seengray}60 & \cellcolor{seengray}\underline{5.6} & \cellcolor{seengray}\textbf{43} & 5.4 & 14.0 & 63 & 44 & 16 & 29 & \cellcolor{tiedblue}\underline{73} & 36 & \cellcolor{wrtint}56 & \cellcolor{wrtint}38 \\
\addlinespace[3pt]
\multicolumn{2}{@{}l}{\textsc{\textcolor{oursblue}{\ours{}: hybrid linear attention}}} &  &  &  &  &  &  &  &  &  &  &  &  &  &  &  &  &  &  &  & &  \\
\cmidrule(r){1-2}
\rowcolor{oursrow}\hspace{3pt}\textcolor{oursblue}{\oursS$^\dagger$} & 121\,M & 4.5 & \cellcolor{tiedblue}\underline{99} & 68 & \cellcolor{tiedblue}89 & 68 & \underline{85} & 53 & \underline{67} & 61 & 5.8 & 39 & 4.9 & \cellcolor{tiedblue}\underline{10.8} & \cellcolor{tiedblue}\textbf{70} & \cellcolor{tiedblue}\underline{55} & \cellcolor{tiedblue}\underline{28} & 31 & 67 & 37 & \cellcolor{wrtint}69 & \cellcolor{wrtint}58 \\
\rowcolor{oursrow}\hspace{3pt}\textcolor{oursblue}{\oursB} & 238\,M & 4.3 & \cellcolor{tiedblue}\underline{99} & \cellcolor{tiedblue}\textbf{71} & \cellcolor{tiedblue}\underline{91} & 67 & \underline{85} & \cellcolor{tiedblue}\underline{55} & \underline{67} & 61 & 5.7 & 39 & \cellcolor{tiedblue}4.6 & 12.7 & \underline{68} & \cellcolor{tiedblue}51 & \cellcolor{tiedblue}\textbf{29} & \cellcolor{tiedblue}34 & 67 & \underline{39} & \cellcolor{wrtint}\underline{75} & \cellcolor{wrtint}\underline{60} \\
\rowcolor{oursrow}\hspace{3pt}\textcolor{oursblue}{\oursL} & 464\,M & \cellcolor{tiedblue}\textbf{4.0} & \underline{99} & \underline{69} & 87 & \cellcolor{tiedblue}\textbf{72} & \cellcolor{tiedblue}\textbf{86} & \cellcolor{tiedblue}\textbf{56} & \cellcolor{tiedblue}\textbf{68} & \cellcolor{tiedblue}\textbf{62} & \cellcolor{tiedblue}\underline{5.6} & 38 & \cellcolor{tiedblue}\textbf{4.0} & 11.4 & 65 & \cellcolor{tiedblue}\textbf{56} & \cellcolor{tiedblue}\underline{28} & \cellcolor{tiedblue}34 & 67 & \cellcolor{tiedblue}\textbf{41} & \cellcolor{wrtint}\textbf{80} & \cellcolor{wrtint}\textbf{69} \\
\bottomrule
\end{tabular}
\end{adjustbox}
\end{table*}

\begin{figure}[!htbp]
\centering
\includegraphics[width=0.7\linewidth]{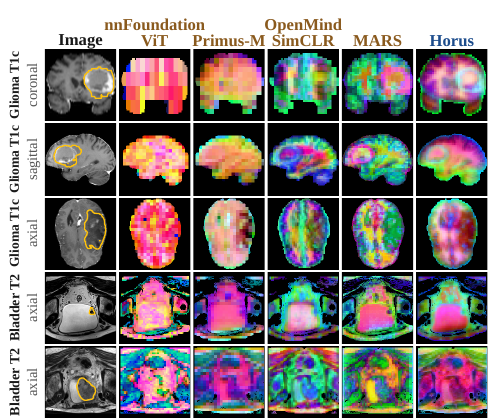}
\caption{\textbf{PCA of frozen features}.
Per scan and encoder, the first three principal components of the features of four depths, mapped to RGB; \ours{}
read at 4\,mm.
Lesions outlined in yellow; colors are not comparable across scans or encoders.}

\label{fig:pca}
\end{figure}

\parhead{Does the lead hold on dense tasks?}
{Yes, narrowly (\cref{tab:dense}): a size of \ours{} has the highest win rate on both domains, but resampling the
datasets puts it first in only about two draws in three (\supmat).}
On the brain, \oursB{} leads MS lesions, HIE and VS + cochlea, and OpenMind SimCLR~\cite{wald2025openmind}, best on WMH
and metastases, is second.
On the body, \oursB{} and \oursS{} lead spine, prostate zones and prostate lesion, while the ViTs lead bladder tumor
and heart.
Even without a head, the frozen features of \ours{} read at 4\,mm follow anatomical boundaries more finely than the
8\,mm tokens of the ViTs (\cref{fig:pca}; features of 25, 50, 75 and 100\,\% of the blocks, or of the 4 and 8\,mm
stages of OpenMind SimCLR and MARS, L2-normalized and concatenated).
Part of this difference comes from the token size, not only from the features: \ours{} reads 4\,mm cells, while
nnFoundation ViT uses $8^3$-voxel patches at native spacing and Primus-M 8\,mm patches after resampling.
The scans and planes were chosen by hand, so the figure illustrates the features rather than measuring them.

\begin{table*}[!htbp]
\centering
\scriptsize
\renewcommand{\arraystretch}{0.95}
\setlength{\tabcolsep}{0.5pt}
\caption{\textbf{Dense tasks}, frozen encoders, all read by the same light probe in the style of Probe3D~\cite{elbanani2024probing}, which never sees the image (\cref{sec:protocol}; maps read per encoder: \supmat). Dice, except fetal landmarks (radial error in mm, $\downarrow$). Same rules and parameter counts as \cref{tab:volume}.}
\label{tab:dense}
\begin{adjustbox}{max width=\linewidth}
\begin{tabular}{@{}lcccccccccccccc@{\hspace{5pt}}cc@{}}
\toprule
 & \multicolumn{9}{c}{Brain} & \multicolumn{5}{c}{Body} & \multicolumn{2}{>{\columncolor{wrtint}}c}{\textbf{Win rate}} \\
\cmidrule(lr){2-10}\cmidrule(lr){11-15}\cmidrule(l){16-17}
 & \makecell[c]{\tiny WMH17\\[-2pt]\tiny\cite{kuijf2019wmh}} & \makecell[c]{\tiny MSLesSeg\\[-2pt]\tiny\cite{guarnera2025mslesseg}} & \makecell[c]{\tiny UCSF-PDGM\\[-2pt]\tiny\cite{calabrese2022ucsfpdgm,calabrese2022ucsfpdgmdata}} & \makecell[c]{\tiny SOOP\\[-2pt]\tiny\cite{absher2024soop}} & \makecell[c]{\tiny BMSR\\[-2pt]\tiny\cite{rudie2024ucsfbmsr}} & \makecell[c]{\tiny BONBID\\[-2pt]\tiny\cite{bao2025bonbid}} & \makecell[c]{\tiny TopCoW\\[-2pt]\tiny\cite{yang2026topcow}} & \makecell[c]{\tiny crossMoDA\\[-2pt]\tiny\cite{shapey2021vestibular,dorent2023crossmoda}} & \makecell[c]{\tiny LFC\\[-2pt]\tiny\cite{gong2025lfc}} & \makecell[c]{\tiny SPIDER\\[-2pt]\tiny\cite{vandergraaf2024spider}} & \multicolumn{2}{c}{\makecell[c]{\tiny Pros.158\\[-2pt]\tiny\cite{adams2022prostate158data,adams2022prostate158}}} & \makecell[c]{\tiny FedBCa\\[-2pt]\tiny\cite{cao2024fedbca}} & \makecell[c]{\tiny HVSMR\\[-2pt]\tiny\cite{pace2024hvsmr}} & & \\
\cmidrule(lr){12-13}
Encoder & WMH & MS & Glioma & Stroke & Mets & HIE & CoW & VS & Fetal$\downarrow$ & Spine & Zones & Lesion & Bladder & Heart & \textbf{brain} & \textbf{body} \\
\midrule
\multicolumn{1}{@{}l}{\textsc{CNN}} &  &  &  &  &  &  &  &  &  &  &  &  &  &  &  & \\
\cmidrule(r){1-1}
\hspace{3pt}MedicalNet$^\ast$ {\color{venuegray}\tiny arXiv'19} & 19 & 22 & 22 & 9 & 9 & 17 & 32 & 29 & 2.3 & 33 & 63 & 5 & 14 & 24 & \cellcolor{wrtint}18 & \cellcolor{wrtint}13 \\
\hspace{3pt}nnFoundation CNN$^\ast$ {\color{venuegray}\tiny arXiv'26} & 52 & \cellcolor{tiedblue}61 & 56 & \cellcolor{seengray}8 & 34 & 12 & 58 & \cellcolor{tiedblue}75 & \underline{1.8} & 25 & 67 & 15 & 23 & 35 & \cellcolor{wrtint}44 & \cellcolor{wrtint}25 \\
\hspace{3pt}OpenMind SimCLR {\color{venuegray}\tiny ICCV'25} & \cellcolor{tiedblue}\textbf{62} & \cellcolor{tiedblue}63 & 69 & \cellcolor{seengray}15 & \cellcolor{tiedblue}\textbf{58} & 19 & 62 & \cellcolor{tiedblue}\underline{78} & 2.0 & 40 & 72 & 22 & 35 & 36 & \cellcolor{wrtint}\underline{64} & \cellcolor{wrtint}48 \\
\hspace{3pt}OpenMind MAE {\color{venuegray}\tiny ICCV'25} & 56 & \cellcolor{tiedblue}63 & 65 & \cellcolor{seengray}15 & 49 & 18 & \cellcolor{tiedblue}\textbf{64} & \cellcolor{tiedblue}77 & 1.9 & 36 & 69 & 22 & 27 & 32 & \cellcolor{wrtint}59 & \cellcolor{wrtint}38 \\
\hspace{3pt}FOMO26 {\color{venuegray}\tiny MICCAI'26} & 49 & \cellcolor{tiedblue}62 & 56 & \cellcolor{seengray}9 & 27 & 9 & 44 & \cellcolor{tiedblue}72 & \cellcolor{tiedblue}\textbf{1.7} & 25 & 65 & 19 & 21 & 29 & \cellcolor{wrtint}41 & \cellcolor{wrtint}23 \\
\addlinespace[3pt]
\multicolumn{1}{@{}l}{\textsc{Swin transformer}} &  &  &  &  &  &  &  &  &  &  &  &  &  &  &  & \\
\cmidrule(r){1-1}
\hspace{3pt}BSF-UKB {\color{venuegray}\tiny MedIA'24} & 22 & 13 & 21 & 3 & 3 & 9 & 45 & 33 & 2.0 & 17 & 55 & 9 & 8 & 27 & \cellcolor{wrtint}14 & \cellcolor{wrtint}7 \\
\hspace{3pt}BSF-ATLAS {\color{venuegray}\tiny MedIA'24} & 19 & 19 & 15 & 2 & 12 & 11 & 52 & 59 & 2.1 & 8 & 59 & 4 & 13 & 15 & \cellcolor{wrtint}17 & \cellcolor{wrtint}3 \\
\hspace{3pt}MARS$^\ast$ {\color{venuegray}\tiny Nat.\,BME'26} & 53 & \cellcolor{tiedblue}63 & 63 & 18 & 51 & 19 & 60 & \cellcolor{tiedblue}75 & \underline{1.8} & 38 & 74 & \cellcolor{tiedblue}\underline{29} & \underline{36} & \cellcolor{tiedblue}\underline{47} & \cellcolor{wrtint}57 & \cellcolor{wrtint}65 \\
\addlinespace[3pt]
\multicolumn{1}{@{}l}{\textsc{ViT}} &  &  &  &  &  &  &  &  &  &  &  &  &  &  &  & \\
\cmidrule(r){1-1}
\hspace{3pt}BrainIAC {\color{venuegray}\tiny Nat.\,Neuro.'26} & 17 & 2 & 21 & \cellcolor{seengray}7 & 3 & 6 & 2 & 3 & 19.2 & -- & -- & -- & -- & -- & \cellcolor{wrtint}3 & \cellcolor{wrtint}-- \\
\hspace{3pt}OpenMind Primus-M {\color{venuegray}\tiny ICCV'25} & 39 & 50 & \underline{72} & \cellcolor{seengray}\textbf{27} & 37 & \cellcolor{tiedblue}20 & 42 & 53 & 1.9 & \underline{46} & \cellcolor{tiedblue}\underline{76} & 20 & \cellcolor{tiedblue}\textbf{44} & 42 & \cellcolor{wrtint}49 & \cellcolor{wrtint}\underline{68} \\
\hspace{3pt}nnFoundation ViT$^\ast$ {\color{venuegray}\tiny arXiv'26} & 33 & 40 & \cellcolor{tiedblue}\textbf{76} & \cellcolor{seengray}\underline{26} & 37 & 13 & 43 & 54 & 1.9 & 41 & 71 & 12 & 30 & \cellcolor{tiedblue}\textbf{47} & \cellcolor{wrtint}44 & \cellcolor{wrtint}48 \\
\addlinespace[3pt]
\multicolumn{1}{@{}l}{\textsc{\textcolor{oursblue}{\ours{}: hybrid linear attention}}} &  &  &  &  &  &  &  &  &  &  &  &  &  &  &  & \\
\cmidrule(r){1-1}
\rowcolor{oursrow}\hspace{3pt}\textcolor{oursblue}{\ours-1024/8} & 57 & \cellcolor{tiedblue}63 & 69 & 22 & 45 & \cellcolor{tiedblue}22 & \cellcolor{tiedblue}\underline{63} & 67 & \underline{1.8} & \underline{46} & \cellcolor{tiedblue}\underline{76} & \cellcolor{tiedblue}\textbf{35} & 34 & \cellcolor{tiedblue}44 & \cellcolor{wrtint}62 & \cellcolor{wrtint}\textbf{72} \\
\rowcolor{oursrow}\hspace{3pt}\textcolor{oursblue}{\ours-1024/16} & \cellcolor{tiedblue}\underline{59} & \cellcolor{tiedblue}\textbf{64} & 68 & 19 & \underline{52} & \cellcolor{tiedblue}\textbf{24} & \cellcolor{tiedblue}\underline{63} & \cellcolor{tiedblue}\textbf{78} & \underline{1.8} & \cellcolor{tiedblue}\textbf{49} & \cellcolor{tiedblue}\textbf{76} & 24 & 35 & 43 & \cellcolor{wrtint}\textbf{68} & \cellcolor{wrtint}\underline{68} \\
\rowcolor{oursrow}\hspace{3pt}\textcolor{oursblue}{\ours-2048/8} & 51 & \cellcolor{tiedblue}\underline{64} & 68 & 23 & \underline{52} & \cellcolor{tiedblue}\underline{23} & 62 & 68 & \underline{1.8} & 44 & \cellcolor{tiedblue}\underline{76} & 26 & \underline{36} & \cellcolor{tiedblue}44 & \cellcolor{wrtint}61 & \cellcolor{wrtint}65 \\

\bottomrule
\end{tabular}
\end{adjustbox}
\end{table*}

\begin{figure*}[!htbp]
\centering
\includegraphics[width=\textwidth]{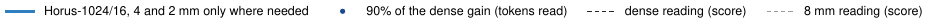}\\[1pt]
\setlength{\tabcolsep}{0pt}
\begin{tabular}{ccccccc}
\includegraphics[width=0.1428\textwidth]{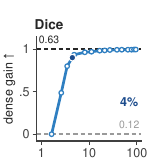} &
\includegraphics[width=0.1428\textwidth]{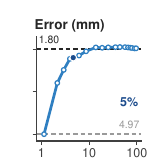} &
\includegraphics[width=0.1428\textwidth]{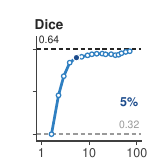} &
\includegraphics[width=0.1428\textwidth]{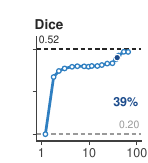} &
\includegraphics[width=0.1428\textwidth]{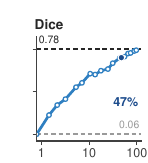} &
\includegraphics[width=0.1428\textwidth]{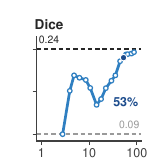} &
\includegraphics[width=0.1428\textwidth]{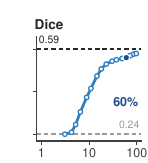} \\
{\footnotesize (a) Circle of Willis} & {\footnotesize (b) Fetal landmarks} & {\footnotesize (c) MS lesions} & {\footnotesize (d) Metastases} & {\footnotesize (e) VS + cochlea} & {\footnotesize (f) Prostate lesion} & {\footnotesize (g) WMH}
\end{tabular}
\caption{\textbf{Fine grains only where they are needed.}  \oursB{}, frozen, with the head of \cref{tab:dense}. Vertical: share of the
dense reading's gain over 8\,mm; horizontal: tokens read, \% of the dense reading (log). Dashed: dense and 8\,mm
readings with their test scores (fetal: radial error, mm); dot: 90\% of the gain. Prostate lesion (16 scans): the
first extra readings add false positives. Other sizes: \supmat}
\label{fig:selective}
\end{figure*}

\parhead{Must every cell be read at 2\,mm?}
No: re-reading at 4 and 2\,mm only the cells the probe calls foreground or is unsure about, with the same frozen
encoder and head, counting every token read ({\cref{sec:selective};} \supmat), \oursB{} recovers 90\% of what the dense reading gains over the 8\,mm one with 4 to 5\%
of its tokens on Circle of Willis, fetal landmarks and MS lesions (\cref{fig:selective}); on fetal landmarks, from
14\% of the tokens, its error falls below the dense one (1.73 against 1.80\,mm).
Targets spread over many small sites need more: 39\% of the tokens on metastases, 47\% on VS + cochlea, 53\% on
prostate lesion and 60\% on WMH{, where reading every cell finely, which hybrid attention keeps affordable,
remains the better choice}.

\parhead{Which size for which task?}
\oursL{}, the widest and with the most attention layers, leads volume-level tasks (win rate 80 on the brain, 69 on the
body); \oursB{}, the deepest, dense brain tasks (68); \oursS{}, dense body tasks (72), 6 Dice ahead of the next
encoder on prostate lesion.

\parhead{What does it cost?}
No other encoder is both more accurate and cheaper (\cref{fig:teaser}, right), since most \ours{} layers scale
linearly with the number of tokens.
On one WMH2017~\cite{kuijf2019wmh} FLAIR volume, \oursL{} read at all four grains costs 37.6 TFLOP and at most 1.0\,s
on an A100 GPU; Primus-M~\cite{wald2026primus} costs 43.2 TFLOP and 1.1\,s, and the similarly sized nnFoundation ViT, 220.2 TFLOP and 3.1\,s.

\subsection{Ablations}
\label{sec:ablations}
Each subtable of \cref{tab:abl} replaces one contribution and reads the frozen tokens of its last block with the same
linear probes, with no selection, on validation: ridge regression on each cell token and on its random ReLU features
for segmentation, a linear head for IDH (variants and probes in \supmat).
In \cref{tab:abl-embed,tab:abl-attn}, each variant is an encoder trained for 3{,}000 training iterations at 16\,mm.

\definecolor{oursblue}{HTML}{1B4B8C}
\definecolor{oursrow}{HTML}{EEF3FA}
\definecolor{worse}{HTML}{A8641E}
\definecolor{better}{HTML}{1B4B8C}
\providecommand{\dn}[1]{\textcolor{worse}{$-$#1}}
\providecommand{\up}[1]{\textcolor{better}{+#1}}
\providecommand{\eq}[1]{\textcolor{black!45}{#1}}
\providecommand{\gn}[2]{#1\,{\scriptsize\textcolor{better}{(+#2)}}}
\begin{table*}[!htbp]
\centering\footnotesize
\caption{\textbf{Encoder ablations} of \oursB{}, read by linear probes on validation; Dice, IDH in AUROC.
\cref{tab:abl-embed,tab:abl-attn}: first row \textcolor{oursblue}{\ours}, other rows the difference from it,
\textcolor{worse}{lower} or \textcolor{better}{higher} (gray: within 0.5), and the cost as a multiple of it: A100
seconds per training iteration (s/it.) and forward TFLOP for one scan read at 4\,mm.
\cref{tab:abl-grain}: pretraining on 16 and 8\,mm cells; in parentheses, the gain over 16\,mm cells only.
CoW: Circle of Willis; VS: VS + cochlea.}
\label{tab:abl}
\setlength{\tabcolsep}{2.6pt}
\captionsetup[subtable]{position=top}
\begin{subtable}[t]{0.355\textwidth}
\centering
\caption{\textbf{Patch embedding}, read at 16 and 8\,mm.}
\label{tab:abl-embed}
\begin{adjustbox}{max width=\linewidth}
\begin{tabular}{@{}lcccc@{}}
\toprule
 & WMH & CoW & VS & IDH \\
\midrule
\rowcolor{oursrow}\textcolor{oursblue}{Kernel, native voxels} & 46.6 & 60.1 & 56.8 & 88.1 \\
Conv3D on 1\,mm & \eq{$-$0.2} & \dn{1.8} & \dn{5.5} & \eq{+0.1} \\
Conv3D, 16 native voxels & \dn{22.6} & \dn{4.4} & \dn{9.2} & \dn{3.6} \\
\bottomrule
\end{tabular}
\end{adjustbox}
\end{subtable}\hfill
\begin{subtable}[t]{0.32\textwidth}
\centering
\caption{\textbf{Attention}, read at 8\,mm.}
\label{tab:abl-attn}
\begin{adjustbox}{max width=\linewidth}
\begin{tabular}{@{}lcccc@{}}
\toprule
 & WMH & CoW & s/it. & TFLOP \\
\midrule
\rowcolor{oursrow}\textcolor{oursblue}{Hybrid, GDN-2$_{3:1}$} & 47.6 & 61.3 & 7.7 & 1250 \\
Attention only & \eq{+0.3} & \up{3.1} & \textcolor{worse}{$\times$1.6} & \textcolor{worse}{$\times$3.7} \\
Linear only & \dn{7.7} & \dn{13.4} & \textcolor{better}{$\times$0.8} & \textcolor{better}{$\times$0.1} \\
\bottomrule
\end{tabular}
\end{adjustbox}
\end{subtable}\hfill
\begin{subtable}[t]{0.275\textwidth}
\centering
\caption{\textbf{Pretraining grains}.}
\label{tab:abl-grain}
\begin{adjustbox}{max width=\linewidth}
\begin{tabular}{@{}lcc@{}}
\toprule
 & read at 8\,mm & read at 4\,mm \\
\midrule
WMH & \gn{49.3}{0.6} & \gn{\textbf{56.6}}{9.3} \\
MS lesions & \gn{51.2}{3.7} & \gn{50.1}{2.4} \\
IDH & \gn{89.5}{0.9} & \gn{87.0}{2.3} \\
\bottomrule
\end{tabular}
\end{adjustbox}
\end{subtable}
\end{table*}

\parhead{Does the token need millimeters?}
For fine structures and thick slices, yes.
We replace the kernel with resampling to 1\,mm before a convolutional patch embedding, as in
OpenMind~\cite{wald2025openmind}, and with patches of 16 native voxels.
Resampling matches the kernel on WMH and IDH (\cref{tab:abl-embed}) but falls behind on the finest structures: the
Circle of Willis vessels, imaged at 0.3\,mm, and VS + cochlea, whose detail averaging erases.
A 16-voxel patch spans 5\,mm in the plane of the Circle of Willis scans but 48\,mm across the 3\,mm slices common in
WMH scans, and one set of weights must read both: its WMH Dice falls to 24.0.
The tokenizer outputs show the same contrast (\supmat).

\parhead{Why hybrid?}
GDN-2 layers alone lose 7.7 Dice on WMH and 13.4 on Circle of Willis (\cref{tab:abl-attn}).
Full attention matches the hybrid on WMH and leads by 3.1 on Circle of Willis, but costs 3.7 times the FLOPs to read one scan at
4\,mm.
One attention block in four makes it affordable to read whole scans at 4\,mm, as in \cref{tab:abl-grain}; the choice
of GDN-2~\cite{hatamizadeh2026gated} among linear-attention layers is in \supmat

\parhead{What do the fine grains add?}
They raise the scores read at 4\,mm on every task, a grain neither variant saw in pretraining (\cref{tab:abl-grain}).
Both variants continue pretraining \oursB{} after 8{,}700 training iterations, all at 16\,mm, for 1{,}500 more with or
without the finer grains; each is read with the same weights on the same native voxels at 8 and 4\,mm.
At 4\,mm they add 9.3 Dice on WMH, where 4\,mm scores overtake 8\,mm ones, and 2.3 AUROC on IDH.
Changing the grain with fixed weights requires tokens in millimeters: a patch of fixed voxels would need resampling
or resized weights for every grain (\cref{sec:embed}).

\section{Conclusion}
\label{sec:conclusion}

We introduced \ours{}, an MRI foundation model whose grain is chosen at inference time, not fixed by the voxel grid or
the architecture: a kernel integrated over native voxels, hybrid linear attention and multi-grain pretraining let the
same weights read a scan at any grain.
On 33 brain and body tasks, its three sizes lead volume-level win rates and a size of \ours{} leads dense ones; re-reading fine cells only where needed keeps most of the gain of a dense reading at a fraction of its cost.
Decoupling the grain from the acquisition grid is a promising design for MRI encoders.

\clearpage
{
    \small
    \setlength{\bibsep}{0.5pt plus 0.3pt}
    \bibliographystyle{ieeenat_fullname}
    \bibliography{main}

\begin{thebibliography}{83}
\providecommand{\natexlab}[1]{#1}
\providecommand{\url}[1]{\texttt{#1}}
\expandafter\ifx\csname urlstyle\endcsname\relax
  \providecommand{\doi}[1]{doi: #1}\else
  \providecommand{\doi}{doi: \begingroup \urlstyle{rm}\Url}\fi

\bibitem[Absher et~al.(2024)Absher, Goncher, Newman-Norlund, Perkins,
  Yourganov, Vargas, Sivakumar, Parti, Sternberg, Teghipco,
  et~al.]{absher2024soop}
John Absher, Sarah Goncher, Roger Newman-Norlund, Nicholas Perkins, Grigori
  Yourganov, Jan Vargas, Sanjeev Sivakumar, Naveen Parti, Shannon Sternberg,
  Alex Teghipco, et~al.
\newblock {The stroke outcome optimization project: Acute ischemic strokes from
  a comprehensive stroke center}.
\newblock \emph{Scientific Data}, 11\penalty0 (1):\penalty0 839, 2024.

\bibitem[Adams et~al.(2022{\natexlab{a}})Adams, Makowski, Engel, Rattunde,
  Busch, Asbach, Niehues, Vinayahalingam, van Ginneken, Litjens,
  et~al.]{adams2022prostate158}
Lisa~C. Adams, Marcus~R. Makowski, G{\"u}nther Engel, Maximilian Rattunde,
  Felix Busch, Patrick Asbach, Stefan~M. Niehues, Shankeeth Vinayahalingam,
  Bram van Ginneken, Geert Litjens, et~al.
\newblock {Prostate158 - An expert-annotated 3T MRI dataset and algorithm for
  prostate cancer detection}.
\newblock \emph{Computers in Biology and Medicine}, 148:\penalty0 105817,
  2022{\natexlab{a}}.

\bibitem[Adams et~al.(2022{\natexlab{b}})Adams, Makowski, Engel, Rattunde,
  Busch, Asbach, Niehues, Vinayahalingam, van Ginneken, Litjens,
  et~al.]{adams2022prostate158data}
Lisa~C. Adams, Marcus~R. Makowski, G{\"u}nther Engel, Maximilian Rattunde,
  Felix Busch, Patrick Asbach, Stefan~M. Niehues, Shankeeth Vinayahalingam,
  Bram van Ginneken, Geert Litjens, et~al.
\newblock {Dataset of prostate MRI annotated for anatomical zones and cancer}.
\newblock \emph{Data in Brief}, 45:\penalty0 108739, 2022{\natexlab{b}}.

\bibitem[Antonelli et~al.(2022)Antonelli, Reinke, Bakas, Farahani,
  Kopp-Schneider, Landman, Litjens, Menze, Ronneberger, Summers,
  et~al.]{antonelli2022medical}
Michela Antonelli, Annika Reinke, Spyridon Bakas, Keyvan Farahani, Annette
  Kopp-Schneider, Bennett~A. Landman, Geert Litjens, Bjoern Menze, Olaf
  Ronneberger, Ronald~M. Summers, et~al.
\newblock The medical segmentation decathlon.
\newblock \emph{Nature Communications}, 13:\penalty0 4128, 2022.

\bibitem[Assran et~al.(2023)Assran, Duval, Misra, Bojanowski, Vincent, Rabbat,
  LeCun, and Ballas]{assran2023self}
Mahmoud Assran, Quentin Duval, Ishan Misra, Piotr Bojanowski, Pascal Vincent,
  Michael Rabbat, Yann LeCun, and Nicolas Ballas.
\newblock {Self-Supervised Learning from Images with a Joint-Embedding
  Predictive Architecture}.
\newblock In \emph{2023 IEEE/CVF Conference on Computer Vision and Pattern
  Recognition (CVPR)}, pages 15619--15629, 2023.

\bibitem[Bakas et~al.(2021)Bakas, Sako, Akbari, Bilello, Sotiras, Shukla,
  Rudie, Flores~Santamaria, Fathi~Kazerooni, Pati,
  et~al.]{bakas2021upenngbmdata}
Spyridon Bakas, Chiharu Sako, Hamed Akbari, Michel Bilello, Aristeidis Sotiras,
  Gaurav Shukla, Jeffrey~D. Rudie, Natali Flores~Santamaria, Anahita
  Fathi~Kazerooni, Sarthak Pati, et~al.
\newblock {Multi-parametric magnetic resonance imaging (mpMRI) scans for de
  novo Glioblastoma (GBM) patients from the University of Pennsylvania Health
  System (UPENN-GBM)}, 2021.
\newblock Dataset (UPENN-GBM, TCIA).

\bibitem[Bakas et~al.(2022)Bakas, Sako, Akbari, Bilello, Sotiras, Shukla,
  Rudie, Santamar{\'i}a, Kazerooni, Pati, et~al.]{bakas2022upenngbm}
Spyridon Bakas, Chiharu Sako, Hamed Akbari, Michel Bilello, Aristeidis Sotiras,
  Gaurav Shukla, Jeffrey~D. Rudie, Natali~Flores Santamar{\'i}a, Anahita~Fathi
  Kazerooni, Sarthak Pati, et~al.
\newblock {The University of Pennsylvania glioblastoma (UPenn-GBM) cohort:
  advanced MRI, clinical, genomics, \& radiomics}.
\newblock \emph{Scientific Data}, 9\penalty0 (1):\penalty0 453, 2022.

\bibitem[Balestriero and LeCun(2025)]{balestriero2025lejepa}
Randall Balestriero and Yann LeCun.
\newblock {LeJEPA: Provable and Scalable Self-Supervised Learning Without the
  Heuristics}.
\newblock arXiv preprint arXiv:2511.08544, 2025.

\bibitem[Bao et~al.(2025)Bao, Song, Bates, Weiss, Foster, Jaimes, Sotardi,
  Zhang, Hirschtick, Grant, et~al.]{bao2025bonbid}
Rina Bao, Ya'nan Song, Sara~V. Bates, Rebecca~J. Weiss, Anna~N. Foster, Camilo
  Jaimes, Susan Sotardi, Yue Zhang, Randy~L. Hirschtick, P.~Ellen Grant, et~al.
\newblock {BOston Neonatal Brain Injury Data for Hypoxic Ischemic
  Encephalopathy (BONBID-HIE): I. MRI and Lesion Labeling}.
\newblock \emph{Scientific Data}, 12\penalty0 (1):\penalty0 53, 2025.

\bibitem[Beck et~al.(2024)Beck, P{\"o}ppel, Spanring, Auer, Prudnikova, Kopp,
  Klambauer, Brandstetter, and Hochreiter]{beck2024xlstm}
Maximilian Beck, Korbinian P{\"o}ppel, Markus Spanring, Andreas Auer,
  Oleksandra Prudnikova, Michael Kopp, G{\"u}nter Klambauer, Johannes
  Brandstetter, and Sepp Hochreiter.
\newblock {xLSTM}: Extended long short-term memory.
\newblock In \emph{Advances in Neural Information Processing Systems}, pages
  107547--107603. Curran Associates, Inc., 2024.

\bibitem[Beyer et~al.(2023)Beyer, Izmailov, Kolesnikov, Caron, Kornblith, Zhai,
  Minderer, Tschannen, Alabdulmohsin, and Pavetic]{beyer2023flexivit}
Lucas Beyer, Pavel Izmailov, Alexander Kolesnikov, Mathilde Caron, Simon
  Kornblith, Xiaohua Zhai, Matthias Minderer, Michael Tschannen, Ibrahim
  Alabdulmohsin, and Filip Pavetic.
\newblock {FlexiViT}: One model for all patch sizes.
\newblock In \emph{2023 IEEE/CVF Conference on Computer Vision and Pattern
  Recognition (CVPR)}, pages 14496--14506, 2023.

\bibitem[Billot et~al.(2023)Billot, Greve, Puonti, Thielscher, Van~Leemput,
  Fischl, Dalca, and Iglesias]{billot2023synthseg}
Benjamin Billot, Douglas~N. Greve, Oula Puonti, Axel Thielscher, Koen
  Van~Leemput, Bruce Fischl, Adrian~V. Dalca, and Juan~Eugenio Iglesias.
\newblock {SynthSeg: Segmentation of brain MRI scans of any contrast and
  resolution without retraining}.
\newblock \emph{Medical Image Analysis}, 86:\penalty0 102789, 2023.

\bibitem[{{BraTS} 2024 Challenge Organizers}(2024)]{bratsorganizers2024goat}
{{BraTS} 2024 Challenge Organizers}.
\newblock {BraTS} 2024 challenge: Generalizability across tumors
  ({BraTS-GoAT}), data access and terms of use.
\newblock Synapse, syn53708249, 2024.
\newblock Accessed 2 November 2026.

\bibitem[Calabrese et~al.(2022{\natexlab{a}})Calabrese, Villanueva-Meyer,
  Rudie, Rauschecker, Baid, Bakas, Cha, Mongan, and
  Hess]{calabrese2022ucsfpdgmdata}
Evan Calabrese, Javier Villanueva-Meyer, Jeffrey Rudie, Andreas Rauschecker,
  Ujjwal Baid, Spyridon Bakas, Soonmee Cha, John Mongan, and Christopher Hess.
\newblock {The University of California San Francisco Preoperative Diffuse
  Glioma MRI (UCSF-PDGM)}, 2022{\natexlab{a}}.
\newblock Dataset (UCSF-PDGM, TCIA).

\bibitem[Calabrese et~al.(2022{\natexlab{b}})Calabrese, Villanueva-Meyer,
  Rudie, Rauschecker, Baid, Bakas, Cha, Mongan, and
  Hess]{calabrese2022ucsfpdgm}
Evan Calabrese, Javier~E. Villanueva-Meyer, Jeffrey~D. Rudie, Andreas~M.
  Rauschecker, Ujjwal Baid, Spyridon Bakas, Soonmee Cha, John~T. Mongan, and
  Christopher~P. Hess.
\newblock {The University of California San Francisco Preoperative Diffuse
  Glioma MRI Dataset}.
\newblock \emph{Radiology: Artificial Intelligence}, 4\penalty0 (6):\penalty0
  e220058, 2022{\natexlab{b}}.

\bibitem[Cao et~al.(2024)Cao, Zou, Zhang, Zhang, Zhang, Wang, Zhang, Lyu, Sun,
  Zhang, et~al.]{cao2024fedbca}
Kangyang Cao, Yujian Zou, Chang Zhang, Weijing Zhang, Jie Zhang, Guojie Wang,
  Chu Zhang, Jiegeng Lyu, Yue Sun, Hongyuan Zhang, et~al.
\newblock {A multicenter bladder cancer MRI dataset and baseline evaluation of
  federated learning in clinical application}.
\newblock \emph{Scientific Data}, 11\penalty0 (1):\penalty0 1147, 2024.

\bibitem[Cao et~al.(2020)Cao, Mirjalili, and Raschka]{cao2020coral}
Wenzhi Cao, Vahid Mirjalili, and Sebastian Raschka.
\newblock Rank consistent ordinal regression for neural networks with
  application to age estimation.
\newblock \emph{Pattern Recognition Letters}, 140:\penalty0 325--331, 2020.

\bibitem[Caron et~al.(2021)Caron, Touvron, Misra, Jegou, Mairal, Bojanowski,
  and Joulin]{caron2021emerging}
Mathilde Caron, Hugo Touvron, Ishan Misra, Herve Jegou, Julien Mairal, Piotr
  Bojanowski, and Armand Joulin.
\newblock {Emerging Properties in Self-Supervised Vision Transformers}.
\newblock In \emph{2021 IEEE/CVF International Conference on Computer Vision
  (ICCV)}, pages 9630--9640, 2021.

\bibitem[Cerri et~al.(2026{\natexlab{a}})Cerri, Munk, Ambsdorf,
  et~al.]{fomo2026challenge}
Stefano Cerri, Asbj{\o}rn Munk, Jakob Ambsdorf, et~al.
\newblock {FOMO26: Foundation Model Challenge for Brain MRI}.
\newblock Zenodo, 2026{\natexlab{a}}.

\bibitem[Cerri et~al.(2026{\natexlab{b}})Cerri, Munk, Llambias, Ambsdorf,
  Machnio, Nersesjan, Krag, Liu, Garc{\'\i}a, Mehdipour~Ghazi,
  et~al.]{cerri2026large}
Stefano Cerri, Asbj{\o}rn Munk, Sebastian~N{\o}rgaard Llambias, Jakob Ambsdorf,
  Julia Machnio, Vardan Nersesjan, Christian~Hedeager Krag, Peirong Liu,
  Pablo~Rocamora Garc{\'\i}a, Mostafa Mehdipour~Ghazi, et~al.
\newblock A large-scale heterogeneous 3d magnetic resonance brain imaging
  dataset for self-supervised learning.
\newblock \emph{Scientific Data}, 13:\penalty0 1351, 2026{\natexlab{b}}.

\bibitem[Chen et~al.(2019)Chen, Ma, and Zheng]{chen2019med3d}
Sihong Chen, Kai Ma, and Yefeng Zheng.
\newblock {Med3D: Transfer Learning for 3D Medical Image Analysis}.
\newblock arXiv preprint arXiv:1904.00625, 2019.

\bibitem[Chen et~al.(2020)Chen, Kornblith, Norouzi, and Hinton]{chen2020simple}
Ting Chen, Simon Kornblith, Mohammad Norouzi, and Geoffrey Hinton.
\newblock {A Simple Framework for Contrastive Learning of Visual
  Representations}.
\newblock In \emph{Proceedings of the 37th International Conference on Machine
  Learning}, pages 1597--1607. PMLR, 2020.

\bibitem[Chu et~al.(2023)Chu, Tian, Zhang, Wang, and Shen]{chu2023conditional}
Xiangxiang Chu, Zhi Tian, Bo Zhang, Xinlong Wang, and Chunhua Shen.
\newblock {Conditional Positional Encodings for Vision Transformers}.
\newblock In \emph{International Conference on Learning Representations
  (ICLR)}, 2023.

\bibitem[Cox(1972)]{cox1972regression}
David~R. Cox.
\newblock Regression models and life-tables.
\newblock \emph{Journal of the Royal Statistical Society: Series B
  (Methodological)}, 34\penalty0 (2):\penalty0 187--220, 1972.

\bibitem[Cox et~al.(2024)Cox, Liu, Stolte, Yang, Liu, See, Ju, and
  Fang]{cox2024brainsegfounder}
Joseph Cox, Peng Liu, Skylar~E. Stolte, Yunchao Yang, Kang Liu, Kyle~B. See,
  Huiwen Ju, and Ruogu Fang.
\newblock {BrainSegFounder: Towards 3D foundation models for neuroimage
  segmentation}.
\newblock \emph{Medical Image Analysis}, 97:\penalty0 103301, 2024.

\bibitem[Dem{\v{s}}ar(2006)]{demsar2006statistical}
Janez Dem{\v{s}}ar.
\newblock Statistical comparisons of classifiers over multiple data sets.
\newblock \emph{Journal of Machine Learning Research}, 7:\penalty0 1--30, 2006.

\bibitem[Di~Martino et~al.(2014)Di~Martino, Yan, Li, Denio, Castellanos,
  Alaerts, Anderson, Assaf, Bookheimer, Dapretto, et~al.]{dimartino2014abide}
A Di~Martino, C-G Yan, Q Li, E Denio, F~X Castellanos, K Alaerts, J~S Anderson,
  M Assaf, S~Y Bookheimer, M Dapretto, et~al.
\newblock {The autism brain imaging data exchange: towards a large-scale
  evaluation of the intrinsic brain architecture in autism}.
\newblock \emph{Molecular Psychiatry}, 19\penalty0 (6):\penalty0 659--667,
  2014.

\bibitem[Dorent et~al.(2023)Dorent, Kujawa, Ivory, Bakas, Rieke, Joutard,
  Glocker, Cardoso, Modat, Batmanghelich, et~al.]{dorent2023crossmoda}
Reuben Dorent, Aaron Kujawa, Marina Ivory, Spyridon Bakas, Nicola Rieke, Samuel
  Joutard, Ben Glocker, Jorge Cardoso, Marc Modat, Kayhan Batmanghelich, et~al.
\newblock {CrossMoDA 2021 challenge: Benchmark of cross-modality domain
  adaptation techniques for vestibular schwannoma and cochlea segmentation}.
\newblock \emph{Medical Image Analysis}, 83:\penalty0 102628, 2023.

\bibitem[El~Banani et~al.(2024)El~Banani, Raj, Maninis, Kar, Li, Rubinstein,
  Sun, Guibas, Johnson, and Jampani]{elbanani2024probing}
Mohamed El~Banani, Amit Raj, Kevis-Kokitsi Maninis, Abhishek Kar, Yuanzhen Li,
  Michael Rubinstein, Deqing Sun, Leonidas Guibas, Justin Johnson, and Varun
  Jampani.
\newblock {Probing the 3D Awareness of Visual Foundation Models}.
\newblock In \emph{Proceedings of the IEEE/CVF Conference on Computer Vision
  and Pattern Recognition (CVPR)}, pages 21795--21806, 2024.

\bibitem[Fonov et~al.(2011)Fonov, Evans, Botteron, Almli, McKinstry, Collins,
  and {Brain Development Cooperative Group}]{fonov2011unbiased}
Vladimir Fonov, Alan~C. Evans, Kelly Botteron, C.~Robert Almli, Robert~C.
  McKinstry, D.~Louis Collins, and {Brain Development Cooperative Group}.
\newblock Unbiased average age-appropriate atlases for pediatric studies.
\newblock \emph{NeuroImage}, 54\penalty0 (1):\penalty0 313--327, 2011.

\bibitem[{Forithmus}(2026)]{forithmus2026mrrate}
{Forithmus}.
\newblock {MR-RATE}: A vision-language foundation model and dataset for
  magnetic resonance imaging.
\newblock Hugging Face dataset.
  \url{https://huggingface.co/datasets/Forithmus/MR-RATE}, 2026.
\newblock Accessed 2026-11-13.

\bibitem[Ghamizi et~al.(2026)Ghamizi, Kanli, Deng, Palissot, Perquin, and
  Keunen]{ghamizi2025brain}
Salah Ghamizi, Georgia Kanli, Yu Deng, Val{\'e}rie Palissot, Magali Perquin,
  and Olivier Keunen.
\newblock {Foundation models for brain imaging: A systematic review}.
\newblock \emph{NeuroImage}, 333:\penalty0 121877, 2026.

\bibitem[Gong et~al.(2025)Gong, Liu, Wang, Liu, Wan, Shi, and Li]{gong2025lfc}
Haifan Gong, Huixian Liu, Yitao Wang, Xiaoling Liu, Xiang Wan, Qiao Shi, and
  Haofeng Li.
\newblock {Fetal Cerebellum Landmark Detection Based on 3D MRI: Method and
  Benchmark}.
\newblock \emph{IEEE Journal of Biomedical and Health Informatics}, 29\penalty0
  (8):\penalty0 5712--5721, 2025.

\bibitem[Grill et~al.(2020)Grill, Strub, Altch{\'e}, Tallec, Richemond,
  Buchatskaya, Doersch, Avila~Pires, Guo, Azar, Piot, Kavukcuoglu, Munos, and
  Valko]{grill2020bootstrap}
Jean-Bastien Grill, Florian Strub, Florent Altch{\'e}, Corentin Tallec,
  Pierre~H. Richemond, Elena Buchatskaya, Carl Doersch, Bernardo Avila~Pires,
  Zhaohan~Daniel Guo, Mohammad~Gheshlaghi Azar, Bilal Piot, Koray Kavukcuoglu,
  R{\'e}mi Munos, and Michal Valko.
\newblock {Bootstrap your own latent: A new approach to self-supervised
  Learning}.
\newblock In \emph{Advances in Neural Information Processing Systems
  (NeurIPS)}, pages 21271--21284, 2020.

\bibitem[Guarnera et~al.(2025)Guarnera, Rondinella, Crispino, Russo,
  Di~Lorenzo, Maimone, Pappalardo, and Battiato]{guarnera2025mslesseg}
Francesco Guarnera, Alessia Rondinella, Elena Crispino, Giulia Russo, Clara
  Di~Lorenzo, Davide Maimone, Francesco Pappalardo, and Sebastiano Battiato.
\newblock {MSLesSeg: baseline and benchmarking of a new Multiple Sclerosis
  Lesion Segmentation dataset}.
\newblock \emph{Scientific Data}, 12\penalty0 (1):\penalty0 920, 2025.

\bibitem[Harsy et~al.(2026)Harsy, Wald, Gotkowski,
  et~al.]{ulrichharsy2026nnfoundation}
Constantin~Ulrich Harsy, Tassilo Wald, Karol Gotkowski, et~al.
\newblock {nnFoundation: 3D Foundation Models for Radiology}.
\newblock arXiv preprint arXiv:2609.26924, 2026.

\bibitem[Hatamizadeh et~al.(2026)Hatamizadeh, Choi, and
  Kautz]{hatamizadeh2026gated}
Ali Hatamizadeh, Yejin Choi, and Jan Kautz.
\newblock Gated {DeltaNet-2}: Decoupling erase and write in linear attention.
\newblock In \emph{Advances in Neural Information Processing Systems
  (NeurIPS)}, 2026.

\bibitem[He et~al.(2022)He, Chen, Xie, Li, Doll{\'a}r, and
  Girshick]{he2022masked}
Kaiming He, Xinlei Chen, Saining Xie, Yanghao Li, Piotr Doll{\'a}r, and Ross
  Girshick.
\newblock {Masked Autoencoders Are Scalable Vision Learners}.
\newblock In \emph{2022 IEEE/CVF Conference on Computer Vision and Pattern
  Recognition (CVPR)}, pages 15979--15988, 2022.

\bibitem[Jordan et~al.(2024)Jordan, Jin, Boza, You, Cesista, Newhouse, and
  Bernstein]{jordan2024muon}
Keller Jordan, Yuchen Jin, Vlado Boza, Jiacheng You, Franz Cesista, Laker
  Newhouse, and Jeremy Bernstein.
\newblock {Muon: An optimizer for hidden layers in neural networks}.
\newblock \url{https://kellerjordan.github.io/posts/muon/}, 2024.

\bibitem[Kaczmarek et~al.(2025)Kaczmarek, Szeto, Nichyporuk, and
  Arbel]{kaczmarek2025}
Emily Kaczmarek, Justin Szeto, Brennan Nichyporuk, and Tal Arbel.
\newblock Building a general {SimCLR} self-supervised foundation model across
  neurological diseases to advance {3D} brain {MRI} diagnoses.
\newblock In \emph{Proceedings of the IEEE/CVF International Conference on
  Computer Vision Workshops (ICCVW)}, pages 1321--1330, 2025.

\bibitem[{Kimi Team}(2025)]{kimi2025linear}
{Kimi Team}.
\newblock {Kimi Linear: An Expressive, Efficient Attention Architecture}.
\newblock \emph{arXiv preprint arXiv:2510.26692}, 2025.

\bibitem[Kondepudi et~al.(2026)Kondepudi, Rao, Zhao, Lyu, Harake, Banerjee,
  Ogle, Joshi, Meissner, Hou, Jiang, Chowdury, Srinivasan, Athey, Gulani,
  Pandey, Lee, and Hollon]{kondepudi2026neurovfm}
Akhil Kondepudi, Akshay Rao, Chenhui Zhao, Yiwei Lyu, Samir Harake, Soumyanil
  Banerjee, Jacob Ogle, Rushikesh Joshi, Anna-Katharina Meissner, Xinhai Hou,
  Cheng Jiang, Asadur Chowdury, Ashok Srinivasan, Brian Athey, Vikas Gulani,
  Aditya Pandey, Honglak Lee, and Todd Hollon.
\newblock Health system learning enables generalist neuroimaging models.
\newblock \emph{Nature Medicine}, 32\penalty0 (8):\penalty0 2831--2837, 2026.

\bibitem[Kuijf et~al.(2019)Kuijf, Casamitjana, Collins, Dadar, Georgiou,
  Ghafoorian, Jin, Khademi, Knight, Li, et~al.]{kuijf2019wmh}
Hugo~J. Kuijf, Adria Casamitjana, D.~Louis Collins, Mahsa Dadar, Achilleas
  Georgiou, Mohsen Ghafoorian, Dakai Jin, April Khademi, Jesse Knight, Hongwei
  Li, et~al.
\newblock {Standardized Assessment of Automatic Segmentation of White Matter
  Hyperintensities and Results of the WMH Segmentation Challenge}.
\newblock \emph{IEEE Transactions on Medical Imaging}, 38\penalty0
  (11):\penalty0 2556--2568, 2019.

\bibitem[Lahoti et~al.(2026)Lahoti, Li, Chen, Wang, Bick, Kolter, Dao, and
  Gu]{lahoti2026mamba3}
Aakash Lahoti, Kevin~Y. Li, Berlin Chen, Caitlin Wang, Aviv Bick, J.~Zico
  Kolter, Tri Dao, and Albert Gu.
\newblock {Mamba-3}: Improved sequence modeling using state space principles.
\newblock In \emph{International Conference on Learning Representations
  (ICLR)}, 2026.

\bibitem[Liang et~al.(2023)Liang, Bommasani, Lee, Tsipras, Soylu, Yasunaga,
  Zhang, Narayanan, Wu, Kumar, et~al.]{liang2023holistic}
Percy Liang, Rishi Bommasani, Tony Lee, Dimitris Tsipras, Dilara Soylu,
  Michihiro Yasunaga, Yian Zhang, Deepak Narayanan, Yuhuai Wu, Ananya Kumar,
  et~al.
\newblock Holistic evaluation of language models.
\newblock \emph{Transactions on Machine Learning Research}, 2023.

\bibitem[Liew et~al.(2022)Liew, Tavenner, Donnelly, Zavaliangos-Petropulu,
  Jeong, Barisano, et~al.]{liew2022atlas}
Sook-Lei Liew, Bethany~P. Tavenner, Miranda~R. Donnelly, Artemis
  Zavaliangos-Petropulu, Jessica~N. Jeong, Giuseppe Barisano, et~al.
\newblock A large, curated, open-source stroke neuroimaging dataset to improve
  lesion segmentation algorithms.
\newblock \emph{Scientific Data}, 9:\penalty0 320, 2022.

\bibitem[Liu et~al.(2026)Liu, Sang, Huang, Wu, Wang, Wu, Zeng, Tian, and
  Wang]{liu2026lad}
Chengcai Liu, Haolin Sang, Xingyu Huang, Yi Wu, Chenghao Wang, Weiqiang Wu,
  Guangjian Zeng, Jie Tian, and Shuo Wang.
\newblock {LAD}: Learnable anisotropic deformation for {3D} medical image
  analysis.
\newblock In \emph{Medical Image Computing and Computer Assisted Intervention
  -- MICCAI 2026}, pages 184--193. Springer Nature Switzerland, 2026.

\bibitem[Liu and Nocedal(1989)]{liu1989limited}
Dong~C. Liu and Jorge Nocedal.
\newblock On the limited memory {BFGS} method for large scale optimization.
\newblock \emph{Mathematical Programming}, 45\penalty0 (1--3):\penalty0
  503--528, 1989.

\bibitem[Liu et~al.(2025)Liu, Puonti, Hu, Gopinath, Sorby-Adams, Alexander,
  Kimberly, and Iglesias]{liu2025brainfm}
Peirong Liu, Oula Puonti, Xiaoling Hu, Karthik Gopinath, Annabel Sorby-Adams,
  Daniel~C. Alexander, W.~Taylor Kimberly, and Juan~E. Iglesias.
\newblock {A Modality-agnostic Multi-task Foundation Model for Human Brain
  Imaging}.
\newblock arXiv preprint arXiv:2509.00549, 2025.

\bibitem[Loshchilov and Hutter(2019)]{loshchilov2019decoupled}
Ilya Loshchilov and Frank Hutter.
\newblock {Decoupled Weight Decay Regularization}.
\newblock In \emph{International Conference on Learning Representations
  (ICLR)}, 2019.

\bibitem[Lou et~al.(2025)Lou, Ying, Liu, Zhou, Zhang, and Yu]{lou2025sdrformer}
Meng Lou, Hanning Ying, Xiaoqing Liu, Hong-Yu Zhou, Yuqin Zhang, and Yizhou Yu.
\newblock {SDR-Former: A Siamese Dual-Resolution Transformer for liver lesion
  classification using 3D multi-phase imaging}.
\newblock \emph{Neural Networks}, 185:\penalty0 107228, 2025.

\bibitem[Luna(2020)]{luna2020petfrog}
Beatriz Luna.
\newblock {PETfrog}, 2020.
\newblock OpenNeuro dataset ds002385, version 1.0.1.

\bibitem[Mager and Hansen(2026)]{mager2026cojepa}
Fabian Mager and Lars~Kai Hansen.
\newblock {Contrastive Joint-Embedding Prediction for Representation Learning
  in Structural MRI}.
\newblock arXiv preprint arXiv:2607.11962, 2026.

\bibitem[Marcus et~al.(2007)Marcus, Wang, Parker, Csernansky, Morris, and
  Buckner]{marcus2007oasis1}
Daniel~S. Marcus, Tracy~H. Wang, Jamie Parker, John~G. Csernansky, John~C.
  Morris, and Randy~L. Buckner.
\newblock {Open Access Series of Imaging Studies (OASIS): Cross-sectional MRI
  Data in Young, Middle Aged, Nondemented, and Demented Older Adults}.
\newblock \emph{Journal of Cognitive Neuroscience}, 19\penalty0 (9):\penalty0
  1498--1507, 2007.

\bibitem[Marcus et~al.(2010)Marcus, Fotenos, Csernansky, Morris, and
  Buckner]{marcus2010oasis2}
Daniel~S. Marcus, Anthony~F. Fotenos, John~G. Csernansky, John~C. Morris, and
  Randy~L. Buckner.
\newblock {Open Access Series of Imaging Studies: Longitudinal MRI Data in
  Nondemented and Demented Older Adults}.
\newblock \emph{Journal of Cognitive Neuroscience}, 22\penalty0 (12):\penalty0
  2677--2684, 2010.

\bibitem[Mazher et~al.(2026)Mazher, Qayyum, Niederer, and
  Alexander]{mazher2026brainnext}
Moona Mazher, Abdul Qayyum, Steven~A. Niederer, and Daniel~C. Alexander.
\newblock {BrainNext: A General-Purpose Self-Supervised Foundation Model for
  Brain MRI Analysis}.
\newblock arXiv preprint arXiv:2607.17782, 2026.

\bibitem[Oquab et~al.(2024)Oquab, Darcet, Moutakanni, Vo, Szafraniec, Khalidov,
  Fernandez, Haziza, Massa, El-Nouby, et~al.]{oquab2024dinov2}
Maxime Oquab, Timoth{\'e}e Darcet, Th{\'e}o Moutakanni, Huy Vo, Marc
  Szafraniec, Vasil Khalidov, Pierre Fernandez, Daniel Haziza, Francisco Massa,
  Alaaeldin El-Nouby, et~al.
\newblock {DINOv2}: Learning robust visual features without supervision.
\newblock \emph{Transactions on Machine Learning Research}, 2024.

\bibitem[Pace et~al.(2024)Pace, Contreras, Romanowicz, Ghelani, Rahaman, Zhang,
  Gao, Jubair, Yeh, Golland, et~al.]{pace2024hvsmr}
Danielle~F. Pace, Hannah T.~M. Contreras, Jennifer Romanowicz, Shruti Ghelani,
  Imon Rahaman, Yue Zhang, Patricia Gao, Mohammad~Imrul Jubair, Tom Yeh, Polina
  Golland, et~al.
\newblock {HVSMR-2.0: A 3D cardiovascular MR dataset for whole-heart
  segmentation in congenital heart disease}.
\newblock \emph{Scientific Data}, 11\penalty0 (1):\penalty0 721, 2024.

\bibitem[Peng et~al.(2021)Peng, Gong, Beckmann, Vedaldi, and
  Smith]{peng2021accurate}
Han Peng, Weikang Gong, Christian~F Beckmann, Andrea Vedaldi, and Stephen~M
  Smith.
\newblock Accurate brain age prediction with lightweight deep neural networks.
\newblock \emph{Medical Image Analysis}, 68:\penalty0 101871, 2021.

\bibitem[Qiu et~al.(2026)Qiu, Wang, Xie, et~al.]{qiu2026mars}
Zelin Qiu, Xi Wang, Zhuoyao Xie, et~al.
\newblock {Large-scale multi-sequence pretraining for generalizable MRI
  analysis in versatile clinical applications}.
\newblock \emph{Nature Biomedical Engineering}, 2026.

\bibitem[Romero et~al.(2022)Romero, Kuzina, Bekkers, Tomczak, and
  Hoogendoorn]{romero2021ckconv}
David~W Romero, Anna Kuzina, Erik~J Bekkers, Jakub~M Tomczak, and Mark
  Hoogendoorn.
\newblock {CKConv}: Continuous kernel convolution for sequential data.
\newblock In \emph{International Conference on Learning Representations
  (ICLR)}, 2022.

\bibitem[Rothe et~al.(2018)Rothe, Timofte, and Van~Gool]{rothe2018dex}
Rasmus Rothe, Radu Timofte, and Luc Van~Gool.
\newblock Deep expectation of real and apparent age from a single image without
  facial landmarks.
\newblock \emph{International Journal of Computer Vision}, 126\penalty0
  (2--4):\penalty0 144--157, 2018.

\bibitem[Rudie et~al.(2024)Rudie, Saluja, Weiss, Nedelec, Calabrese, Colby,
  Laguna, Mongan, Braunstein, Hess, et~al.]{rudie2024ucsfbmsr}
Jeffrey~D. Rudie, Rachit Saluja, David~A. Weiss, Pierre Nedelec, Evan
  Calabrese, John~B. Colby, Benjamin Laguna, John Mongan, Steve Braunstein,
  Christopher~P. Hess, et~al.
\newblock {The University of California San Francisco Brain Metastases
  Stereotactic Radiosurgery (UCSF-BMSR) MRI Dataset}.
\newblock \emph{Radiology: Artificial Intelligence}, 6\penalty0 (2):\penalty0
  e230126, 2024.

\bibitem[Sagan(1994)]{sagan1994space}
Hans Sagan.
\newblock \emph{Space-Filling Curves}.
\newblock Springer-Verlag, New York, 1994.

\bibitem[Shapey et~al.(2021)Shapey, Kujawa, Dorent, Wang, Dimitriadis,
  Grishchuk, Paddick, Kitchen, Bradford, Saeed, et~al.]{shapey2021vestibular}
Jonathan Shapey, Aaron Kujawa, Reuben Dorent, Guotai Wang, Alexis Dimitriadis,
  Diana Grishchuk, Ian Paddick, Neil Kitchen, Robert Bradford, Shakeel~R.
  Saeed, et~al.
\newblock {Segmentation of vestibular schwannoma from MRI, an open annotated
  dataset and baseline algorithm}.
\newblock \emph{Scientific Data}, 8\penalty0 (1):\penalty0 286, 2021.

\bibitem[Sim{\'e}oni et~al.(2026)Sim{\'e}oni, Vo, Seitzer,
  et~al.]{simeoni2025dinov3}
Oriane Sim{\'e}oni, Huy~V. Vo, Maximilian Seitzer, et~al.
\newblock {DINOv3}.
\newblock \emph{Transactions on Machine Learning Research}, 2026.
\newblock arXiv:2508.10104.

\bibitem[Souza et~al.(2018)Souza, Lucena, Garrafa, Gobbi, Saluzzi, Appenzeller,
  Rittner, Frayne, and Lotufo]{souza2018cc359}
Roberto Souza, Oeslle Lucena, Julia Garrafa, David Gobbi, Marina Saluzzi,
  Simone Appenzeller, Let{\'i}cia Rittner, Richard Frayne, and Roberto Lotufo.
\newblock {An open, multi-vendor, multi-field-strength brain MR dataset and
  analysis of publicly available skull stripping methods agreement}.
\newblock \emph{NeuroImage}, 170:\penalty0 482--494, 2018.

\bibitem[{\v S}tajduhar et~al.(2017){\v S}tajduhar, Mamula, Mileti{\'c}, and
  {\"U}nal]{stajduhar2017kneemri}
Ivan {\v S}tajduhar, Mihaela Mamula, Damir Mileti{\'c}, and G{\"o}zde {\"U}nal.
\newblock {Semi-automated detection of anterior cruciate ligament injury from
  MRI}.
\newblock \emph{Computer Methods and Programs in Biomedicine}, 140:\penalty0
  151--164, 2017.

\bibitem[Sudlow et~al.(2015)Sudlow, Gallacher, Allen, Beral, Burton, Danesh,
  et~al.]{sudlow2015ukbiobank}
Cathie Sudlow, John Gallacher, Naomi Allen, Valerie Beral, Paul Burton, John
  Danesh, et~al.
\newblock {UK Biobank}: An open access resource for identifying the causes of a
  wide range of complex diseases of middle and old age.
\newblock \emph{PLOS Medicine}, 12\penalty0 (3):\penalty0 e1001779, 2015.

\bibitem[Tajbakhsh et~al.(2020)Tajbakhsh, Jeyaseelan, Li, Chiang, Wu, and
  Ding]{tajbakhsh2020embracing}
Nima Tajbakhsh, Laura Jeyaseelan, Qian Li, Jeffrey~N. Chiang, Zhihao Wu, and
  Xiaowei Ding.
\newblock Embracing imperfect datasets: A review of deep learning solutions for
  medical image segmentation.
\newblock \emph{Medical Image Analysis}, 63:\penalty0 101693, 2020.

\bibitem[Tak et~al.(2026)Tak, Garomsa, Zapaishchykova,
  et~al.]{tak2026generalizable}
Divyanshu Tak, Biniam~A. Garomsa, Anna Zapaishchykova, et~al.
\newblock {A generalizable foundation model for analysis of human brain MRI}.
\newblock \emph{Nature Neuroscience}, 29\penalty0 (4):\penalty0 945--956, 2026.

\bibitem[{The ADHD-200 Consortium}(2012)]{adhd2002012consortium}
{The ADHD-200 Consortium}.
\newblock The {ADHD-200} consortium: A model to advance the translational
  potential of neuroimaging in clinical neuroscience.
\newblock \emph{Frontiers in Systems Neuroscience}, 6:\penalty0 62, 2012.

\bibitem[van~den Oord et~al.(2018)van~den Oord, Li, and
  Vinyals]{oord2019representationlearningcontrastivepredictive}
Aaron van~den Oord, Yazhe Li, and Oriol Vinyals.
\newblock Representation learning with contrastive predictive coding, 2018.

\bibitem[van~der Graaf et~al.(2024)van~der Graaf, van Hooff, Buckens, Rutten,
  van Susante, Kroeze, de~Kleuver, van Ginneken, and
  Lessmann]{vandergraaf2024spider}
Jasper~W. van~der Graaf, Miranda~L. van Hooff, Constantinus F.~M. Buckens,
  Matthieu Rutten, Job L.~C. van Susante, Robert~Jan Kroeze, Marinus de
  Kleuver, Bram van Ginneken, and Nikolas Lessmann.
\newblock {Lumbar spine segmentation in MR images: a dataset and a public
  benchmark}.
\newblock \emph{Scientific Data}, 11\penalty0 (1):\penalty0 264, 2024.

\bibitem[Wald et~al.(2025{\natexlab{a}})Wald, Ulrich, Lukyanenko, Goncharov,
  Paderno, Miller, Maerkisch, Jaeger, and Maier-Hein]{wald2025revisiting}
Tassilo Wald, Constantin Ulrich, Stanislav Lukyanenko, Andrei Goncharov,
  Alberto Paderno, Maximilian Miller, Leander Maerkisch, Paul Jaeger, and Klaus
  Maier-Hein.
\newblock {Revisiting MAE pre-training for 3D medical image segmentation}.
\newblock In \emph{2025 IEEE/CVF Conference on Computer Vision and Pattern
  Recognition (CVPR)}, pages 5186--5196, 2025{\natexlab{a}}.

\bibitem[Wald et~al.(2025{\natexlab{b}})Wald, Ulrich, Suprijadi, Ziegler,
  Nohel, Peretzke, K{\"o}hler, and Maier-Hein]{wald2025openmind}
Tassilo Wald, Constantin Ulrich, Jonathan Suprijadi, Sebastian Ziegler, Michal
  Nohel, Robin Peretzke, Gregor K{\"o}hler, and Klaus Maier-Hein.
\newblock {An OpenMind for 3D Medical Vision Self-supervised Learning}.
\newblock In \emph{2025 IEEE/CVF International Conference on Computer Vision
  (ICCV)}, pages 23839--23879, 2025{\natexlab{b}}.

\bibitem[Wald et~al.(2026)Wald, Roy, Isensee, Ulrich, Ziegler, Trofimova,
  Stock, Baumgartner, K{\"o}hler, and Maier-Hein]{wald2026primus}
Tassilo Wald, Saikat Roy, Fabian Isensee, Constantin Ulrich, Sebastian Ziegler,
  Dasha Trofimova, Raphael Stock, Michael Baumgartner, Gregor K{\"o}hler, and
  Klaus Maier-Hein.
\newblock Primus: Enforcing attention usage for {3D} medical image
  segmentation.
\newblock \emph{Transactions on Machine Learning Research (TMLR)}, 2026.

\bibitem[Wang et~al.(2026)Wang, Ye, Xia, Xu, Wen, and Liu]{wang2026flexibrain}
Mo Wang, Wenhao Ye, Junfeng Xia, Minghao Xu, Hongkai Wen, and Quanying Liu.
\newblock {FlexiBrain: Resolution-Agnostic Voxel-Level Encoding for Native
  fMRI}.
\newblock In \emph{Computer Vision -- ECCV 2026}, pages 432--449, Cham, 2026.
  Springer Nature Switzerland.

\bibitem[Wei et~al.(2018)Wei, Zhuang, Ai, Chen, Yang, Liu, Wang, Sun, and
  Qiu]{wei2018sald}
Dongtao Wei, Kaixiang Zhuang, Lei Ai, Qunlin Chen, Wenjing Yang, Wei Liu,
  Kangcheng Wang, Jiangzhou Sun, and Jiang Qiu.
\newblock {Structural and functional brain scans from the cross-sectional
  Southwest University adult lifespan dataset}.
\newblock \emph{Scientific Data}, 5\penalty0 (1):\penalty0 180134, 2018.

\bibitem[Wiesenfarth et~al.(2021)Wiesenfarth, Reinke, Landman, Eisenmann, Saiz,
  Cardoso, Maier-Hein, and Kopp-Schneider]{wiesenfarth2021methods}
Manuel Wiesenfarth, Annika Reinke, Bennett~A. Landman, Matthias Eisenmann,
  Laura~Aguilera Saiz, M.~Jorge Cardoso, Lena Maier-Hein, and Annette
  Kopp-Schneider.
\newblock Methods and open-source toolkit for analyzing and visualizing
  challenge results.
\newblock \emph{Scientific Reports}, 11:\penalty0 2369, 2021.

\bibitem[Xing et~al.(2024)Xing, Ye, Yang, Liu, and Zhu]{xing2024segmamba}
Zhaohu Xing, Tian Ye, Yijun Yang, Guang Liu, and Lei Zhu.
\newblock {SegMamba}: Long-range sequential modeling mamba for {3D} medical
  image segmentation.
\newblock In \emph{Medical Image Computing and Computer Assisted Intervention
  (MICCAI)}, pages 578--588, 2024.

\bibitem[Yang et~al.(2026)Yang, Musio, Ma, Juchler, Paetzold, Al-Maskari,
  H{\"o}her, Li, Hamamci, Sekuboyina, et~al.]{yang2026topcow}
Kaiyuan Yang, Fabio Musio, Yihui Ma, Norman Juchler, Johannes~C. Paetzold, Rami
  Al-Maskari, Luciano H{\"o}her, Hongwei~Bran Li, Ibrahim~Ethem Hamamci, Anjany
  Sekuboyina, et~al.
\newblock {The TopCoW Challenge --- Topology-Aware Circle of Willis
  Segmentation for CT and MR Angiography}.
\newblock \emph{NEJM AI}, 3\penalty0 (8):\penalty0 AIdbp2500994, 2026.

\bibitem[Zuo et~al.(2014)Zuo, Anderson, Bellec, et~al.]{zuo2014corr}
Xi-Nian Zuo, Jeffrey~S Anderson, Pierre Bellec, et~al.
\newblock {An open science resource for establishing reliability and
  reproducibility in functional connectomics}.
\newblock \emph{Scientific Data}, 1\penalty0 (1):\penalty0 140049, 2014.

\end{thebibliography}
}

\makeatletter\renewcommand{\beginappendix}{\clearpage\appendix{\mhug@titlefont\color{mhugink}Supplementary Material\par}\vspace{4pt}\suppressfloats[t]}\makeatother
\beginappendix
\crefalias{section}{appendix}
\crefalias{subsection}{subappendix}
\crefalias{subsubsection}{subsubappendix}
\renewcommand{\dblfloatpagefraction}{0.8}

\raggedbottom   %
\makeatletter\setlength{\@fptop}{0pt}\makeatother   %

\noindent This supplementary material contains:
\begin{itemize}
\setlength{\itemsep}{0pt}\setlength{\parskip}{0pt}
\item \cref{sec:supp-training}, \emph{Implementation details}: the grain schedule of pretraining, the random search
over the settings of the objective, and the hyperparameters of the three sizes.
\item \cref{sec:supp-data}, \emph{Datasets}: the sources of the pretraining pool, how it is built, and the 33 tasks of
the benchmark.
\item \cref{sec:supp-protocol}, \emph{Evaluation details}: how each encoder is read, the volume-level probes, the light
probe of the dense tasks, and the win rate with its robustness.
\item \cref{sec:supp-abl}, \emph{Ablation details}: how the ablation encoders are trained and read, and further
ablations on the pretraining loss, the linear-attention layer, the reading grain and the curve.
\item \cref{sec:supp-selective}, \emph{Selective fine reading}: the procedure, its cost and the results for the three
sizes.
\end{itemize}

\section{Implementation details}
\label{sec:supp-training}

\cref{tab:supp-hparams} lists the hyperparameters of the three sizes, of the objective and of the dense probe.

\begin{table*}[!htbp]
\centering
\scriptsize
\setlength{\tabcolsep}{2.8pt}   %
\renewcommand{\arraystretch}{1.08}
\caption{\textbf{Hyperparameters of the three sizes of \ours{}, of multi-grain LeJEPA and of the dense probe.}
Left: the encoder and the pretraining of each size, then the settings the three sizes share.
Attention: which blocks are full-attention blocks, the others are GDN-2 layers; Grain stages: stages of the grain
schedule of \cref{sec:supp-training} that the size is trained on.
Right: views and objective of multi-grain LeJEPA ($d$: encoder width; level weights $w_\ell$ and $\lambda$ as in
\cref{eq:loss}), and the light probe of the dense tasks, the same for every encoder.
$\lambda$, the level weights and the augmentation strengths are unrounded because they come from the random search of
\cref{sec:supp-training}: 12 runs of 760 training iterations at width 512.
}
\label{tab:supp-hparams}
\begin{adjustbox}{max width=\linewidth}
\begin{tabular}{@{}lccc@{\hspace{2em}}ll@{}}
\toprule
& \oursS{} & \oursB{} & \oursL{} & \multicolumn{2}{l}{\emph{Shared by the three sizes}} \\
\midrule
\multicolumn{4}{@{}>{\columncolor{archgray}[0pt][0pt]}l}{\emph{Encoder}} & \multicolumn{2}{>{\columncolor{archgray}[0pt][0pt]}l@{}}{\emph{Views and objective}} \\
Width, blocks & 1024, 8 & 1024, 16 & 2048, 8 & Boxes & 2 global (50--100\% of the foreground box), 6 local (3--8 cells) \\
Heads & $16{\times}64$ & $16{\times}64$ & $32{\times}64$ & Views & 2 per box, up to 4{,}096 cells each \\
Attention & every 4th & every 4th & every 2nd & Box jitter & shift up to 0.25 of the side, scale $e^{u}$, $|u| \le 0.25$ \\
Parameters & 121.3M & 238.5M & 464.0M & Intensity & gamma 0.19, scale 0.063, shift 0.032, noise 0.013 \\
\multicolumn{4}{@{}>{\columncolor{archgray}[0pt][0pt]}l}{\emph{Pretraining}} & Thick slices & probability 0.3, slabs of 4 or 8\,mm \\
Initialization & \oursB{}, blocks 1--8 & random & random & Masking & cubes of 1--2 cells, 20--50\% of one view \\
Peak learning rate & $4{\times}10^{-4}$ & $4{\times}10^{-4}$ & $2{\times}10^{-4}$ & Level weights & view 0.16, cube $2^3$ 0.26, cube $4^3$ 0.26, \\
Warmup steps & 20 & 300 & 300 &  & volume 0.16, session 0.16 \\
Grain stages & last only & all 7 & all 7 & SIGReg~\cite{balestriero2025lejepa} & $\lambda = 0.076$; 256 directions, 17 points \\
Iterations & 2{,}600 & 24{,}000 & 23{,}750 & Projection heads & $2d \to 1024 \to 1024 \to 64$ \\
\multicolumn{4}{@{}>{\columncolor{archgray}[0pt][0pt]}l}{\emph{Shared}} & \multicolumn{2}{>{\columncolor{archgray}[0pt][0pt]}l@{}}{\emph{Dense probe, every encoder}} \\
Kernel & \multicolumn{3}{l}{16 cubic B-splines per axis, 16\,mm cells} & Maps & LayerNorm per cell, BatchNorm, $1{\times}1$ to 64 channels \\
Curves & \multicolumn{3}{l}{raster, Morton, Hilbert; 48 cube symmetries} & Grid & one $\sim$2\,mm grid on the annotation, maps summed \\
Optimizer & \multicolumn{3}{l}{Muon~\cite{jordan2024muon} (block matrices), AdamW~\cite{loshchilov2019decoupled}} & Heads & linear, or $2\times$[$3^3$ conv, InstanceNorm, LeakyReLU] \\
Regularization & \multicolumn{3}{l}{weight decay 0.05, gradient clip 1.0} & Selection & head and maps on validation, per encoder and task \\
Learning rate & \multicolumn{3}{l}{constant, then $\times0.3$ on plateaus, three times} & Training & 2{,}000 iterations, AdamW $10^{-3}$, weight decay 0.01 \\
Batch & \multicolumn{3}{l}{up to 96 scans, 262{,}144 cells of 16\,mm} & Schedule & warm-up 15\%, cosine to 0 \\
Sampling & \multicolumn{3}{l}{by dataset and modality, share $\propto n^{0.5}$} & Crops & $80^3$ grid points, batch 2, 1/3 on foreground \\
\bottomrule
\end{tabular}
\end{adjustbox}
\end{table*}

\parhead{Grain schedule.}
Each pretraining iteration uses one grain, taken from a fixed cycle that grows in seven stages: 16\,mm only, then
$\{16, 8\}$, $\{16, 8, 8\}$, $\{16, 8, 8, 4\}$, $\{16, 8, 8, 4, 4\}$, $\{16, 8, 8, 4, 4, 2\}$ and
$\{16, 8, 8, 4, 4, 2, 2\}$\,mm, so the 16\,mm grain keeps a share of the iterations at every stage.
A stage ends when the loss on its finest grain stops falling: it drops by less than 3\% per 1{,}000 iterations
between two windows of 250 iterations, at two checks in a row.
After the last stage, the same rule on the loss of the whole cycle multiplies the learning rate by 0.3, three times;
then the pretraining ends.
\oursL{} follows the same schedule.
\oursS{} starts from the first 8 blocks of the trained \oursB{} and trains for 2{,}600 iterations of the last
stage.

{\parhead{Random search.}
The objective has eight settings that interact: $\lambda$, the ratio of the global to the cube weights, masking
ratio and cube size, global and local box sizes, augmentation strength and data mix.
A grid over them is out of reach, so we ran twelve runs of 760 iterations at width 512 and depth 8, each drawing all
eight at once ($\lambda$ log-uniform in $[0.02, 0.1]$, weight ratio log-uniform in $[0.25, 4]$).
Each run is scored by probes on seven volume-level tasks, on subjects outside every test split, and by glioma
segmentation Dice on validation subjects.
We kept the run that is best on both (probe score 0.444, Dice 0.340).
Neither $\lambda$ nor the weight ratio ranks the runs (Spearman $|\rho| \le 0.2$ on both scores).
The three runs best on Dice give each cube level 0.18--0.26 of the loss, while runs below 0.12 or above 0.31 stay
under 0.30 Dice.
The chosen run leads the next two by less than the gap between two seeds of one configuration (0.33 and 0.29 Dice),
so the search finds a region of good settings rather than an optimum.}

\FloatBarrier   %

\section{Datasets}
\label{sec:supp-data}

\begin{figure}[!htbp]
\centering
\includegraphics[width=0.6\linewidth]{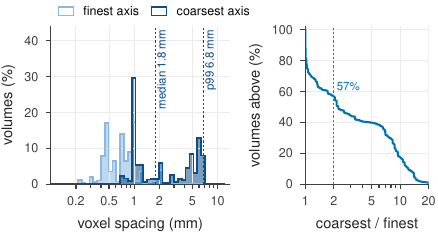}
\caption{\textbf{The pretraining volumes are read at widely different, often anisotropic spacings.}
Left: spacing of the finest and coarsest voxel axis of each of the 977{,}613 volumes of the pool
(\cref{tab:pretrain}); the coarsest axis has a median of 1.8\,mm and a
99th percentile of 6.8\,mm. Right: share of volumes whose coarsest spacing exceeds the finest by more than a given
factor; 57\% exceed a factor of two.}
\label{fig:supp-spacing}
\end{figure}

\parhead{Pretraining pool.}
\cref{tab:supp-pretrain} lists the five sources of the pool, with volumes and subjects counted after the removals
described below.
Subjects do not repeat across sources, so the per-source subject counts add up to 136{,}864.
MR-RATE~\cite{forithmus2026mrrate} holds 72\% of the volumes, all from one hospital.
FOMO300K~\cite{cerri2026large} holds most of the rest, in 33 cohorts with 14 kinds of series.
SALD~\cite{wei2018sald}, PETfrog~\cite{luna2020petfrog} and CoRR~\cite{zuo2014corr} are small and contain only
T1-weighted volumes.
We download only the NYU\_2 site of CoRR; its other sites enter through the copy that FOMO300K redistributes.
Most volumes are anisotropic, and their coarsest axis ranges up to several millimeters (\cref{fig:supp-spacing}).

\begin{table*}[!htbp]
\centering
\scriptsize
\setlength{\tabcolsep}{2.4pt}
\caption{\textbf{Pretraining pool: 977{,}613 brain MRI volumes of 136{,}864 subjects from five public sources,} one row
per source, counted after removing every benchmark subject and every repeated scan (\cref{sec:supp-data}).
\cref{tab:supp-pretrain-contrast}: T1c: contrast-enhanced T1w; --: none. $^{a}$Angiography. $^{b}$Nine other contrasts.
\cref{tab:supp-pretrain-subjects}: no subject is in two sources; NC: non-commercial.
$^{c}$CC BY-NC-SA 4.0, with a data use agreement for some cohorts; MR-RATE: non-commercial.
Sites as stated by the sources (SALD: Southwest University; PETfrog: not stated; CoRR: the NYU\_2 site, the other
CoRR sites enter through FOMO300K); access as stated by the provider (PETfrog: OpenNeuro ds002385).}
\label{tab:supp-pretrain}
\begin{subtable}[t]{0.61\textwidth}
\centering
\begin{adjustbox}{max width=\linewidth}
\begin{tabular}[t]{@{\extracolsep{\fill}}lrrrrrrrr@{}}
\toprule
Source & T1w & T2w & FLAIR & DWI & SWI & T1c & Other & Total \\
\midrule
MR-RATE~\cite{forithmus2026mrrate} & 258{,}455 & 194{,}822 & 178{,}512 & -- & 72{,}933 & -- & 164$^{a}$ & 704{,}886 \\
FOMO300K~\cite{cerri2026large} & 76{,}775 & 32{,}286 & 18{,}349 & 104{,}798 & -- & 12{,}127 & 27{,}417$^{b}$ & 271{,}752 \\
SALD~\cite{wei2018sald} & 494 & -- & -- & -- & -- & -- & -- & 494 \\
PETfrog~\cite{luna2020petfrog} & 254 & -- & -- & -- & -- & -- & -- & 254 \\
CoRR~\cite{zuo2014corr} & 227 & -- & -- & -- & -- & -- & -- & 227 \\
\midrule
Pool & 336{,}205 & 227{,}108 & 196{,}861 & 104{,}798 & 72{,}933 & 12{,}127 & 27{,}581 & 977{,}613 \\
\bottomrule
\end{tabular}
\end{adjustbox}
\caption{Volumes per contrast.}
\label{tab:supp-pretrain-contrast}
\end{subtable}\hfill
\begin{subtable}[t]{0.37\textwidth}
\centering
\begin{adjustbox}{max width=\linewidth}
\begin{tabular}[t]{@{\extracolsep{\fill}}lrll@{}}
\toprule
Source & Subj. & Sites & Access \\
\midrule
MR-RATE~\cite{forithmus2026mrrate} & 83{,}393 & 1 hospital & gated, NC \\
FOMO300K~\cite{cerri2026large} & 52{,}728 & 33 cohorts & gated, NC$^{c}$ \\
SALD~\cite{wei2018sald} & 494 & 1 site & open (INDI) \\
PETfrog~\cite{luna2020petfrog} & 149 & -- & open (OpenNeuro) \\
CoRR~\cite{zuo2014corr} & 100 & NYU\_2 & open (INDI) \\
\midrule
Pool & 136{,}864 & & \\
\bottomrule
\end{tabular}
\end{adjustbox}
\caption{Subjects and provenance.}
\label{tab:supp-pretrain-subjects}
\end{subtable}
\end{table*}

\parhead{How the pool is built.}
The pool excludes every benchmark subject and holds each scan once (\cref{sec:protocol}).
From MR-RATE we keep only the brain series; its spine and body series, reports and labels are not used.
FOMO300K series are kept by contrast as listed in \cref{tab:supp-pretrain}, diffusion-weighted volumes included.
Identical images that carry different IDs are kept once.
FOMO300K redistributes copies of other public datasets.
Each copy is matched to its original by subject ID and dropped; for CoRR, the NYU\_2 subjects of the FOMO300K copy
are removed.
Image matching removes the copies that IDs miss: 15 ABIDE-I~\cite{dimartino2014abide} subjects in the
ADHD-200~\cite{adhd2002012consortium} cohort of FOMO300K, 87 ABIDE-I subjects in CoRR NYU\_2, and the UPENN-GBM~\cite{bakas2022upenngbm,bakas2021upenngbmdata}
subjects in the BraTS~\cite{bratsorganizers2024goat} and Medical Segmentation Decathlon~\cite{antonelli2022medical}
cohorts of FOMO300K.
Each volume is then reoriented to the closest RAS orientation and divided by the 99th percentile of its positive
voxels (x/p99); it is not resampled, cropped or registered.

\parhead{Benchmark.}
\begin{table*}[!htbp]
\centering
\scriptsize
\setlength{\tabcolsep}{1.5pt}

\caption{\textbf{Benchmark tasks and datasets.} One row per task and dataset, with the same rows as the benchmark tables. Seq.: input sequences, most frequent first. Subj., Vol.: subjects and volumes used. Train/Val/Test: subjects in the first split. Spacing: median spacing of the finest / coarsest voxel axis, one number when they coincide. Size: median size in voxels. Spacing and size are given along the voxel axes of each volume, not along anatomical axes. Target: binary and ordinal labels as subjects per class; regressions as mean $\pm$ standard deviation over subjects; survival as events over subjects and median overall survival (OS) in days; segmentation as the number of foreground classes, the median foreground volume per subject and, for lesion tasks, the median number of lesions per subject, counted as 26-connected components; les.: lesions; bal.\ acc.: balanced accuracy. $^{\dagger}$The official test set is kept fixed; elsewhere the five splits re-split the subjects. Dense tasks train on at most 400 training and 100 validation volumes and test on all test volumes; mask statistics use every volume, so for stroke they cover all its volumes. UPENN-GBM gives survival only for deceased patients, so every subject is an event. OASIS-2 subjects are labeled at their first visit. Pfirrmann grades range from 1 to 5. Abbreviations in \cref{tab:volume,tab:dense}: Dem.: dementia; Grade: WHO grade; Surv.: survival; Load: MS load (MSLesSeg) and WMH load (WMH2017); Hern.: herniation; Pfirr.: Pfirrmann; PCa: prostate cancer; Lesion: liver lesion (LLD-MMRI) and prostate lesion (Prostate158); MS: MS lesions; Mets: metastases; CoW: Circle of Willis; VS: VS + cochlea; Fetal: fetal landmarks; Zones: prostate zones; Bladder: bladder tumor.}
\label{tab:supp-tasks}
\begin{adjustbox}{max width=\linewidth}
\begin{tabular}{@{}l >{\raggedright\arraybackslash}p{2.5cm} l r r c c c >{\raggedright\arraybackslash}p{2.6cm} l@{}}
\toprule
Task & Dataset & Seq. & Subj. & Vol. & Train/Val/Test & Spacing (mm) & Size (vox) & Target & Metric \\
\midrule
\multicolumn{10}{@{}>{\columncolor{archgray}[0pt][0pt]}l@{}}{\textit{Brain, volume-level tasks}} \\
Age & CC-359~\cite{souza2018cc359} & T1w & 359 & 359 & 251/36/72 & 1 & 192$\times$256$\times$256 & 53.5 $\pm$ 7.8 y & MAE (years) \\
Sex & CC-359~\cite{souza2018cc359} & T1w & 359 & 359 & 251/36/72 & 1 & 192$\times$256$\times$256 & F 183 / M 176 & AUROC \\
Autism & ABIDE-I~\cite{dimartino2014abide} & T1w & 1{,}102 & 1{,}102 & 772/110/220 & 1 / 1.2 & 160$\times$256$\times$256 & ASD 531 / TC 571 & AUROC \\
Dementia, single visit & OASIS-1~\cite{marcus2007oasis1} & T1w & 105 & 105 & 73/11/21 & 1 / 1.25 & 256$\times$256$\times$128 & CDR$>$0 37 / CDR 0 68 & AUROC \\
Dementia, longitudinal & OASIS-2~\cite{marcus2010oasis2} & T1w & 150 & 373 & 105/15/30 & 1 / 1.25 & 256$\times$256$\times$128 & CDR$>$0 65 / CDR 0 85 & AUROC \\
IDH & UCSF-PDGM~\cite{calabrese2022ucsfpdgm,calabrese2022ucsfpdgmdata} & FLAIR/T1w/T1c/T2w & 495 & 2{,}004 & 347/49/99 & 1 & 240$\times$240$\times$155 & mut. 103 / wt 392 & AUROC \\
WHO grade & UCSF-PDGM~\cite{calabrese2022ucsfpdgm,calabrese2022ucsfpdgmdata} & FLAIR/T1w/T1c/T2w & 495 & 2{,}004 & 347/49/99 & 1 & 240$\times$240$\times$155 & grade 2--4: 56/\allowbreak 43/\allowbreak 396 & QWK \\
NIHSS & SOOP~\cite{absher2024soop} & FLAIR/T1w & 1{,}106 & 2{,}212 & 770/120/216 & 0.49 / 0.9 & 336$\times$480$\times$512 & 8.0 $\pm$ 7.9 & MAE (points) \\
mRS-90 & SOOP~\cite{absher2024soop} & FLAIR/T1w & 738 & 1{,}476 & 516/75/147 & 0.49 / 0.9 & 336$\times$448$\times$400 & mRS 0--6: 112/\allowbreak 167/\allowbreak 106/\allowbreak 109/\allowbreak 147/\allowbreak 54/\allowbreak 43 & QWK \\
Survival, glioma & UCSF-PDGM~\cite{calabrese2022ucsfpdgm,calabrese2022ucsfpdgmdata} & FLAIR/T1w/T1c/T2w & 494 & 2{,}000 & 346/49/99 & 1 & 240$\times$240$\times$155 & 247/494 events, OS 421 d & C-index \\
Survival, GBM & UPENN-GBM~\cite{bakas2022upenngbm,bakas2021upenngbmdata} & FLAIR/T1w/T1c/T2w & 585 & 2{,}340 & 406/60/119 & 1 & 240$\times$240$\times$155 & 585/585 events, OS 390 d & C-index \\
MS load & MSLesSeg~\cite{guarnera2025mslesseg}$^{\dagger}$ & FLAIR/T1w/T2w & 75 & 342 & 45/8/22 & 1 & 182$\times$218$\times$182 & 10.8 $\pm$ 13.0 ml & MAE (ml) \\
WMH load & WMH2017~\cite{kuijf2019wmh}$^{\dagger}$ & FLAIR/T1w & 170 & 340 & 43/17/110 & 0.98 / 3 & 232$\times$256$\times$48 & 16.9 $\pm$ 21.6 ml & MAE (ml) \\
\multicolumn{10}{@{}>{\columncolor{archgray}[0pt][0pt]}l@{}}{\textit{Brain, dense tasks}} \\
WMH & WMH2017~\cite{kuijf2019wmh}$^{\dagger}$ & FLAIR/T1w & 170 & 340 & 43/17/110 & 0.98 / 3 & 232$\times$256$\times$48 & 1 class, 11.2 ml, 57 les. & Dice \\
MS lesions & MSLesSeg~\cite{guarnera2025mslesseg}$^{\dagger}$ & FLAIR & 75 & 114 & 45/8/22 & 1 & 182$\times$218$\times$182 & 1 class, 5.4 ml, 25 les. & Dice \\
Glioma & UCSF-PDGM~\cite{calabrese2022ucsfpdgm,calabrese2022ucsfpdgmdata} & FLAIR/T1w/T1c/T2w & 495 & 2{,}004 & 347/49/99 & 1 & 240$\times$240$\times$155 & 1 class, 81.8 ml, 1 les. & Dice \\
Stroke & SOOP~\cite{absher2024soop} & T1w/FLAIR & 1{,}441 & 2{,}777 & 1{,}010/144/287 & 0.49 / 0.9 & 336$\times$512$\times$512 & 1 class, 10.0 ml, 3 les. & Dice \\
Metastases & UCSF-BMSR~\cite{rudie2024ucsfbmsr} & T1c & 314 & 461 & 219/32/63 & 0.86 / 1.5 & 256$\times$256$\times$106 & 1 class, 3.0 ml, 4 les. & Dice \\
HIE & BONBID-HIE~\cite{bao2025bonbid}$^{\dagger}$ & ADC & 133 & 133 & 76/13/44 & 1.38 / 2.2 & 160$\times$160$\times$45 & 1 class, 2.8 ml, 6 les. & Dice \\
Circle of Willis & TopCoW~\cite{yang2026topcow} & TOF-MRA & 125 & 125 & 88/12/25 & 0.3 / 0.6 & 480$\times$580$\times$186 & 13 classes, 2.8 ml & Dice \\
VS + cochlea & crossMoDA~\cite{shapey2021vestibular,dorent2023crossmoda} & T1c & 105 & 105 & 73/11/21 & 0.82 / 1.5 & 256$\times$256$\times$50 & 2 classes, 1.6 ml & Dice \\
Fetal landmarks & LFC~\cite{gong2025lfc}$^{\dagger}$ & T2w & 180 & 180 & 102/18/60 & 0.6 & 153$\times$184$\times$160 & 6 points & MRE (mm) \\
\multicolumn{10}{@{}>{\columncolor{archgray}[0pt][0pt]}l@{}}{\textit{Body, volume-level tasks}} \\
Modic & SPIDER~\cite{vandergraaf2024spider} & T2w/T1w & 218 & 447 & 152/22/44 & 0.59 / 3.31 & 25$\times$448$\times$424 & yes 149 / no 69 & AUROC \\
Herniation & SPIDER~\cite{vandergraaf2024spider} & T2w/T1w & 218 & 447 & 152/22/44 & 0.59 / 3.31 & 25$\times$448$\times$424 & yes 65 / no 153 & AUROC \\
Pfirrmann & SPIDER~\cite{vandergraaf2024spider} & T2w/T1w & 218 & 447 & 152/22/44 & 0.59 / 3.31 & 25$\times$448$\times$424 & grade 1--5: 10/\allowbreak 9/\allowbreak 50/\allowbreak 54/\allowbreak 95 & QWK \\
ACL tear & KneeMRI~\cite{stajduhar2017kneemri} & PDw & 909 & 917 & 637/91/181 & 0.56 / 3.6 & 320$\times$320$\times$31 & 683/\allowbreak 171/\allowbreak 55 (intact/partial/full) & QWK \\
Prostate cancer & Prostate158~\cite{adams2022prostate158data,adams2022prostate158} & ADC/T2w & 139 & 278 & 98/14/27 & 0.4 / 3 & 270$\times$270$\times$25 & cancer 82 / none 57 & AUROC \\
Liver lesion & LLD-MMRI~\cite{lou2025sdrformer} & T1c/T1w/DWI/T2w & 498 & 3{,}984 & 348/50/100 & 0.78 / 3.5 & 91$\times$91$\times$17 & 7 classes, 46--157 each & bal.\ acc. \\
\multicolumn{10}{@{}>{\columncolor{archgray}[0pt][0pt]}l@{}}{\textit{Body, dense tasks}} \\
Spine & SPIDER~\cite{vandergraaf2024spider} & T2w/T1w & 218 & 447 & 152/22/44 & 0.59 / 3.31 & 25$\times$448$\times$424 & 19 classes, 351.8 ml & Dice \\
Prostate zones & Prostate158~\cite{adams2022prostate158data,adams2022prostate158} & T2w & 139 & 139 & 98/14/27 & 0.4 / 3 & 270$\times$270$\times$25 & 2 classes, 52.4 ml & Dice \\
Prostate lesion & Prostate158~\cite{adams2022prostate158data,adams2022prostate158} & ADC & 82 & 82 & 58/8/16 & 0.4 / 3 & 270$\times$270$\times$24 & 1 class, 1.6 ml, 1 les. & Dice \\
Bladder tumor & FedBCa~\cite{cao2024fedbca} & T2w & 221 & 221 & 155/22/44 & 0.62 / 3.5 & 320$\times$320$\times$23 & 1 class, 4.9 ml & Dice \\
Heart & HVSMR-2.0~\cite{pace2024hvsmr} & SSFP & 40 & 40 & 28/5/7 & 0.66 / 0.75 & 512$\times$403$\times$160 & 8 classes, 150.2 ml & Dice \\
\bottomrule
\end{tabular}
\end{adjustbox}
\end{table*}

\cref{tab:supp-tasks} describes the 33 tasks of the 20 benchmark datasets: sequences, split sizes, spacing,
size and target.
Four datasets have an official test set, which stays fixed: MSLesSeg~\cite{guarnera2025mslesseg}, WMH2017~\cite{kuijf2019wmh},
BONBID-HIE~\cite{bao2025bonbid} and the fetal brain LFC~\cite{gong2025lfc}.
Five datasets are in the training data of another foundation model, possibly with test subjects: OASIS-1~\cite{marcus2007oasis1},
OASIS-2~\cite{marcus2010oasis2}, ABIDE-I~\cite{dimartino2014abide}, UPENN-GBM~\cite{bakas2022upenngbm,bakas2021upenngbmdata}
and SOOP~\cite{absher2024soop}.

\FloatBarrier   %

\section{Evaluation details}
\label{sec:supp-protocol}

Each encoder reads a volume as the code of its repository does.
The probes then apply the same summaries, heads and selection to every encoder (\cref{sec:protocol}).
\cref{tab:supp-readouts} lists the inputs and the feature maps read.

\begin{table*}[!htbp]
\centering
\scriptsize
\setlength{\tabcolsep}{11.8pt}
\caption{\textbf{How each encoder is run for the volume-level probes.}
Every encoder keeps the preprocessing and the input of its repository; the summaries, the heads and their selection
are the same for all (\cref{sec:supp-protocol}).
RAS: reoriented to RAS.
Spacing: voxel size given to the encoder (native: not resampled; resized: the volume is resized to the input size).
Input: what one forward pass reads (crop: centered on the foreground; SW: sliding window of the downstream code, maps
stitched).
Maps read: feature maps summarized by the probes, by stride in input voxels or by depth (depth quartiles: blocks at
1/4, 1/2, 3/4 and the end).
Emb.: global embedding defined by the repository.
$^{a}$Over voxels above 0, background filled with noise.
$^{b}$Intensities $[-1000,1000]$ mapped to $[0,1]$, the repository default.
$^{c}$Over the voxels other than 0.
$^{d}$Bias field correction, rigid registration to a 1\,mm template and skull stripping, then resized to $96^3$.
$^{e}$Divided by the 99th percentile of the voxels above 0.
$^\ast$Pretraining included body scans.}
\label{tab:supp-readouts}
\begin{adjustbox}{max width=\linewidth}
\begin{tabular}{@{}l c l l l l c@{}}
\toprule
Encoder & RAS & Spacing & Intensity & Input & Maps read & Emb. \\
\midrule
\multicolumn{1}{@{}l}{\textsc{CNN}} & & & & & & \\
\cmidrule(r){1-1}
\hspace{3pt}MedicalNet$^\ast$ {\color{venuegray}\tiny arXiv'19} & -- & resized & z-score$^{a}$ & volume at $56{\times}448{\times}448$ & stride 8 & \checkmark \\
\hspace{3pt}nnFoundation CNN$^\ast$ {\color{venuegray}\tiny arXiv'26} & -- & native & z-score & crop $192^3$ + SW & strides 16, 32 & \checkmark \\
\hspace{3pt}OpenMind SimCLR, MAE {\color{venuegray}\tiny ICCV'25} & -- & 1\,mm & z-score & crop $160^3$ + SW & strides 16, 32 & \checkmark \\
\hspace{3pt}FOMO26 {\color{venuegray}\tiny MICCAI'26} & \checkmark & native & z-score & central crop $160^3$ & strides 16, 32 & \checkmark \\
\addlinespace[3pt]
\multicolumn{1}{@{}l}{\textsc{Swin transformer}} & & & & & & \\
\cmidrule(r){1-1}
\hspace{3pt}BSF-UKB {\color{venuegray}\tiny MedIA'24} & \checkmark & native & window$^{b}$ & SW $96^3$ & strides 16, 32 & \checkmark \\
\hspace{3pt}BSF-ATLAS {\color{venuegray}\tiny MedIA'24} & -- & resized & raw & volume at $96^3$ & strides 16, 32 & \checkmark \\
\hspace{3pt}MARS$^\ast$ {\color{venuegray}\tiny Nat.\,BME'26} & \checkmark & 1\,mm & z-score$^{c}$ & crop $96^3$ + SW & strides 16, 32 & \checkmark \\
\addlinespace[3pt]
\multicolumn{1}{@{}l}{\textsc{ViT}} & & & & & & \\
\cmidrule(r){1-1}
\hspace{3pt}BrainIAC {\color{venuegray}\tiny Nat.\,Neuro.'26} & -- & resized$^{d}$ & z-score & volume at $96^3$ & depth quartiles & \checkmark \\
\hspace{3pt}OpenMind Primus-M {\color{venuegray}\tiny ICCV'25} & -- & 1\,mm & z-score & crop $160^3$ + SW & depth quartiles & \checkmark \\
\hspace{3pt}nnFoundation ViT$^\ast$ {\color{venuegray}\tiny arXiv'26} & -- & native & z-score & crop $192^3$ + SW & depth quartiles & \checkmark \\
\addlinespace[3pt]
\multicolumn{1}{@{}l}{\textsc{\textcolor{oursblue}{\ours{}: hybrid linear attention}}} & & & & & & \\
\cmidrule(r){1-1}
\multicolumn{1}{@{}>{\columncolor{oursrow}[0pt][\tabcolsep]}l}{\hspace{3pt}\textcolor{oursblue}{\ours{}}} &
\cellcolor{oursrow}-- & \cellcolor{oursrow}native & \cellcolor{oursrow}$/\,$p99$^{e}$ &
\cellcolor{oursrow}volume, 16 and 8\,mm cells & \cellcolor{oursrow}depth quartiles &
\multicolumn{1}{>{\columncolor{oursrow}[\tabcolsep][0pt]}c@{}}{--} \\
\bottomrule
\end{tabular}
\end{adjustbox}
\end{table*}

\parhead{Summaries.}
Each layer we read gives a feature map: one feature vector per spatial position (a voxel of a CNN stage, or a
token of a transformer or of \ours{}).
The probes do not take the map as input, but a fixed-length summary of it.
There are three summaries: the mean of the vectors; the mean concatenated with their per-channel standard deviation;
and the mean concatenated with the square root of their covariance, projected on its 64 leading principal directions.
The principal directions are estimated on volumes of tuning subjects, which belong to no split's test set.
For every encoder alike, the selection of \cref{sec:protocol} chooses among the summaries of each feature map
alone, the summaries of all its maps concatenated, and the global embedding of its repository, if any.

\parhead{Heads and selection.}
Two heads read each summary: a linear layer and an MLP with one hidden layer of 256 units, both fitted with
full-batch L-BFGS~\cite{liu1989limited}.
The loss follows the target: class-balanced cross-entropy for classification, CORAL~\cite{cao2020coral} for ordinal
grades, binned soft labels for regression~\cite{rothe2018dex, peng2021accurate} and the Cox partial likelihood~\cite{cox1972regression} for survival.
The summary, the head and the L2 weight (7 values from $10^{-5}$ to 10) are chosen together on the validation
split and evaluated once on test.
On a small dataset, the 10\% validation split holds only a few subjects.
When it has fewer than 25, the choice is made by 3-fold cross-validation on the training and validation subjects
together, and the chosen head is refitted on both.
The rule is the same for every encoder and never reads the test split.

\parhead{Sliding window.}
When a repository's official input is a single crop, we also run the sliding window of its downstream code (window
of the recommended patch size, 50\% overlap, Gaussian weights) and stitch the window maps on the feature grid of the
padded volume, so that the probes can also read the whole volume.

\parhead{Dense probe.}
The dense tasks of \cref{tab:dense} are read by one light probe, the same for every encoder, trained on frozen
feature maps in the style of Probe3D~\cite{elbanani2024probing}.
The probe never sees the image, so the score is the encoder's alone.
Each map gets a LayerNorm per cell, a BatchNorm and a $1{\times}1$ projection to 64 channels.
The maps are then interpolated trilinearly to one grid of about 2\,mm on the annotation and summed.
The linear head is a $1{\times}1$ convolution to the classes; the convolutional head puts two $3^3$ convolutions with
instance normalization before it.
The logits are interpolated to the voxels of the annotation.

Each encoder is read through the maps it exposes: for the CNN and Swin encoders, the stages at strides 16 and 8; for
the ViTs, the patch tokens with the blocks at a quarter, half and three quarters of the
depth~\cite{elbanani2024probing}, and a copy pooled $2\times$; for MedicalNet~\cite{chen2019med3d}, its stride-8 map;
for \ours{}, its 16 and 8\,mm cells.
On the fine-detail tasks, the maps go down to 4 and 2\,mm: these are the tasks whose targets are thinner than two
8\,mm cells (WMH, MS lesions, metastases, Circle of Willis, VS + cochlea, prostate lesion) or are points (fetal
landmarks).
The thickness is
measured on the training labels as the diameter of the largest sphere inside the structure that holds the median
target voxel: 8 to 14\,mm on these lesion tasks, 25 to 32\,mm on glioma, HIE, prostate zones and bladder tumor.
The finer maps are strides 4 and 2 of the CNN and Swin encoders and the 4 and 2\,mm cells of \ours{}, read on
the whole volume.
ViTs and MedicalNet have no finer map, and a map whose cells are under 1.75\,mm is not used.
For each encoder and task the head and the subset of maps are chosen on validation.
Every head trains on the same crops ($80^3$ points of the 2\,mm grid, batch 2, one third centered on a foreground
voxel, no augmentation) in the same order, for 2{,}000 training iterations with AdamW~\cite{loshchilov2019decoupled} (learning
rate $10^{-3}$, weight decay 0.01, 15\% warm-up, cosine decay).
The loss is cross-entropy and soft Dice at the voxels of the annotation (fetal landmarks: spheres of 4\,mm, error
at the argmax).
The best-validation checkpoint is tested once on the first split.

\parhead{Win rate.}
On each task, an encoder beats another when its score is better by more than one standard error of the difference;
its win rate is the share of the other encoders it beats, averaged over the tasks of a domain.
The other encoders are those with a score on the task, the other two sizes of \ours{} included.
Without the threshold, this is the mean win rate of HELM~\cite{liang2023holistic} and, with no ties, a rescaled
mean rank~\cite{demsar2006statistical}.
The threshold counts differences within the noise of a task as ties, as in the significance rankings of
challenges~\cite{wiesenfarth2021methods}.
The share of encoders beaten lies between 0 and 1 whatever the metric, so every task weighs the same.

For volume-level tasks, the standard error comes from the paired differences of the two encoders over the five splits
($\mathrm{sd}/\sqrt5$).
For dense tasks, tested on one split, and for tasks with an official fixed test set, it combines the two encoders'
standard errors over the test subjects (Dice: their 95\% interval over subjects divided by 3.92; MAE and MRE: half-normal;
AUROC and C-index: Hanley--McNeil) as $\sqrt{(s_a^2+s_b^2)/2}$, assuming a correlation of 0.5 between two encoders
read on the same subjects.

\parhead{How robust is the ranking?}
On volume-level tasks the order holds; on dense tasks the lead is within the noise of the benchmark
(\cref{tab:supp-winrate}).
At 0 and 2 standard errors, the three sizes of \ours{} keep the three highest volume-level win rates on the brain and
on the body.
Each size, ranked against the 11 other encoders only, keeps a volume-level win rate of 65 to 85.
When the datasets are resampled with replacement (10{,}000 draws), a size of \ours{} has the highest volume-level win
rate in 98\% of the draws on the brain and 79\% on the body, which has only four datasets.
On dense tasks, a size of \ours{} is first in 68\% of the draws on the brain and 61\% on the body, OpenMind SimCLR
and Primus-M in about a third.
At 2 standard errors, OpenMind SimCLR ties \oursS{} for first on the brain.

\begin{table}[!htbp]
\centering
\scriptsize
\setlength{\tabcolsep}{3pt}
\caption{\textbf{Robustness of the win rate: the order holds on volume-level tasks; on dense tasks the lead is within
the noise.}
Win rate (\%): share of the other encoders that an encoder beats by more than a threshold, averaged over the tasks of
a domain.
0, 1, 2\,SE: threshold at 0, 1 (as in \cref{tab:volume,tab:dense}) and 2 standard errors of the difference.
vs.\ 11: each size of \ours{} against the 11 other encoders only, without the other two sizes, at 1 standard error.
First: share of 10{,}000 draws of the datasets, with replacement, in which the encoder has the highest win rate (ties
counted for each).
Last row of each block: the best other encoder at 1 standard error.}
\label{tab:supp-winrate}
\begin{adjustbox}{max width=\linewidth}
\begin{tabular}{@{}llccccc@{}}
\toprule
 & Encoder & 0\,SE & 1\,SE & 2\,SE & vs.\ 11 & First (\%) \\
\midrule
\multirow{4}{*}{Volume, brain} & \oursS{} & 79 & 69 & 55 & 80 & 0 \\
 & \oursB{} & 83 & 75 & 57 & 83 & 20 \\
 & \oursL{} & 90 & 80 & 66 & 85 & 78 \\
 & Primus-M & 70 & 63 & 46 & -- & 3 \\
\midrule
\multirow{4}{*}{Volume, body} & \oursS{} & 78 & 58 & 47 & 65 & 3 \\
 & \oursB{} & 82 & 60 & 47 & 68 & 0 \\
 & \oursL{} & 83 & 69 & 49 & 80 & 76 \\
 & Primus-M & 58 & 46 & 28 & -- & 13 \\
\midrule
\multirow{4}{*}{Dense, brain} & \oursS{} & 76 & 62 & 56 & 72 & 5 \\
 & \oursB{} & 87 & 68 & 54 & 75 & 60 \\
 & \oursL{} & 74 & 61 & 50 & 70 & 3 \\
 & OpenMind SimCLR & 72 & 64 & 56 & -- & 33 \\
\midrule
\multirow{4}{*}{Dense, body} & \oursS{} & 82 & 72 & 63 & 80 & 49 \\
 & \oursB{} & 82 & 68 & 57 & 78 & 12 \\
 & \oursL{} & 83 & 65 & 55 & 78 & 0 \\
 & Primus-M & 75 & 68 & 58 & -- & 33 \\
\bottomrule
\end{tabular}
\end{adjustbox}
\end{table}

\FloatBarrier   %

\section{Ablation details}
\label{sec:supp-abl}

\parhead{How are the ablation encoders trained?}
For \cref{tab:abl-embed,tab:abl-attn}, we train one encoder per variant with the recipe of \oursB{} (width 1024,
16 blocks, attention every fourth block) for 3{,}000 training iterations, at the 16\,mm grain only, on the same data.
Only the ablated part changes, and each encoder reads the scans as in its training.

\begin{figure*}[!htbp]
\centering
\includegraphics[width=0.9\textwidth]{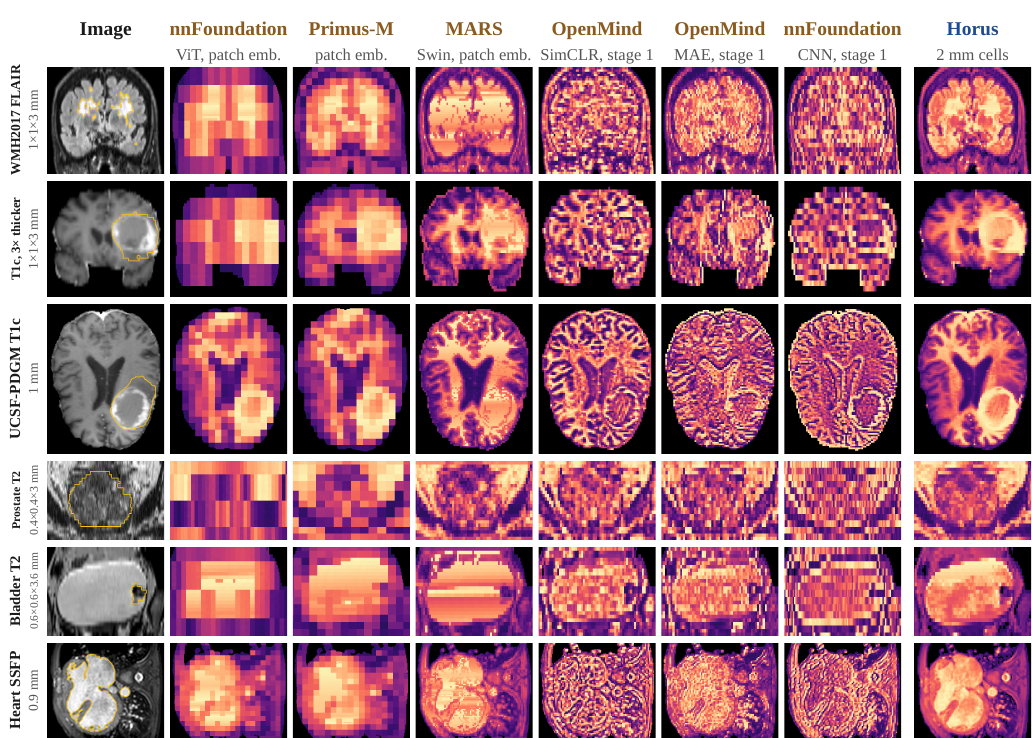}
\caption{\textbf{Patches of voxels stretch with the slice thickness; cells in millimeters do not.}
First principal component of the output of each tokenizer, before any block, fitted per scan (scans chosen by hand;
annotations outlined).
Columns: the patch embeddings of nnFoundation ViT~\cite{ulrichharsy2026nnfoundation} ($8^3$ native voxels, which span
$8{\times}24$\,mm on the $1{\times}1{\times}3$\,mm FLAIR), of Primus-M~\cite{wald2026primus} (after resampling to
1\,mm) and of MARS~\cite{qiu2026mars} (Swin, $2^3$ voxels after resampling to 1\,mm); the first stage (stride 2) of the
three CNNs, which have no tokenizer and whose first component follows edges and texture; the 2\,mm cells of \ours{}.
Rows: a FLAIR scan of WMH; a T1c scan of glioma with every three slices averaged into one, and the same scan at 1\,mm;
T2 scans of prostate zones and bladder tumor; an SSFP scan of heart.
The first component of a linear tokenizer is close to the local mean intensity: the maps show token footprints, not
semantics, and part of the sharpness of \ours{} comes from its 2\,mm cells, smaller than the 8\,mm patches.}
\label{fig:supp-tokenizer}
\end{figure*}

\parhead{What does each embedding variant change?}
\emph{Kernel, native voxels} is \ours{}.
\emph{Conv3D on 1\,mm} applies the kernel to every scan after linear resampling to 1\,mm.
On that grid a 16\,mm cell holds $16^3$ voxels, so the kernel equals a convolutional patch embedding of $16^3$ voxels on
the 1\,mm grid of OpenMind~\cite{wald2025openmind}; at 8\,mm its weights are resized to $8^3$ voxels.
\emph{Conv3D, 16 native voxels} embeds patches of $16^3$ native voxels, whatever their spacing.
This is the scheme of the nnFoundation ViT~\cite{ulrichharsy2026nnfoundation}, which uses $8^3$-voxel patches, at the
16-voxel side of our base cell.
Its tokens change physical size with the scanner, and it is read at its own 16-voxel patch.
The other two variants are read at 16 and 8\,mm together, as the encoders of
\cref{tab:volume,tab:dense}: the token of each 8\,mm cell with the token of its 16\,mm parent.
\cref{fig:supp-tokenizer} shows the output of each tokenizer on six scans.

\parhead{What does attention cost?}
\emph{Linear only} has 16 GDN-2~\cite{hatamizadeh2026gated} layers.
\emph{Attention only} is a ViT of 16 full-attention layers, the quadratic-cost reference.
The hybrid has one full-attention layer in four.
The parameter counts are within 5\%.
Cost is measured once for every variant, with the \oursB{} architecture on one A100.
A training iteration of 96 scans (forward and backward of the encoder, 24 sequences of 2{,}731 tokens per GPU, times
four GPUs) takes 7.7 GPU-seconds for the hybrid, 12.7 with attention only and 6.1 with GDN-2 layers only.
One forward pass over 262{,}144 tokens, a scan read at 4\,mm, takes 7.1, 24.5 and 1.3\,s.
FLOPs are counted from the layer shapes: 2 FLOPs per multiply-add of every matrix product, $4L^2d$ per attention layer
over $L$ tokens of width $d$, and $4d_kd_vH$ per token for the GDN-2 recurrence, a lower bound for its chunked kernel.
That forward pass costs 1{,}250, 4{,}618 and 127 TFLOP.
A training iteration costs 406, 485 and 380 TFLOP: its short sequences make attention cheap in FLOPs, so the table
reports its measured time instead.

\parhead{Which linear-attention layer?}
GDN-2~\cite{hatamizadeh2026gated} leads mLSTM~\cite{beck2024xlstm} on Circle of Willis (63.7 against 62.7 Dice)
and on prostate zones (80.0 against 78.7).
mLSTM replaces the GDN-2 layers in the same hybrid, at the same cost within 10\%.
Both are trained for 7{,}000 training iterations at 16\,mm with the recipe of \oursB{}, and read as in \cref{tab:abl}.
Mamba-3~\cite{lahoti2026mamba3} in the same hybrid trails GDN-2 on the dense tasks.

\parhead{How are the grain variants trained?}
The two variants of \cref{tab:abl-grain} continue the pretraining of \oursB{} after 8{,}700 training
iterations, all at 16\,mm, from its full training state.
Both run 1{,}500 more training iterations with the same recipe and learning rate, without decay.
\emph{16\,mm only} keeps the 16\,mm grain.
\emph{16 and 8\,mm} cycles the grain over 16, 8, 8\,mm across training iterations, with global views read on the whole
scan at 16\,mm (\cref{sec:pretrain}).
Neither variant sees 4\,mm cells in training.

\parhead{How are the ablations read?}
Every task of \cref{tab:abl} is read by the same linear probe on the frozen tokens of the last block, with no selection
of block or probe.
For segmentation, the probe is a ridge regression on the cell token and on 4{,}096 random ReLU features of it.
It is scored on the native voxels, as Dice on the validation set of the first split (17, 12, 11, 12 and 14 volumes for
WMH, Circle of Willis, VS + cochlea, MS lesions and prostate zones).
For IDH (163 subjects), we report the AUROC of one fixed linear head, cross-fitted over two halves of the subjects;
with 35 IDH-mutant subjects it moves by about 1 point across subject permutations.

\parhead{Multi-grain LeJEPA or another objective?}
Multi-grain LeJEPA leads I-JEPA and SimCLR on every task, and MAE on all four tasks once training continues to
7{,}000 iterations.
For \cref{tab:supp-loss-objective}, we train the encoder of \cref{tab:abl-embed,tab:abl-attn} with other objectives on the
same views.
I-JEPA~\cite{assran2023self} reads the unmasked views with an exponential moving average of the encoder and of the
projection heads, whose momentum rises from $0.996$ to $1$ over training on a cosine schedule, the values of the
official I-JEPA configurations~\cite{assran2023self}.
A predictor regresses its embeddings at every level of multi-grain LeJEPA, with a stop-gradient and no SIGReg.
SimCLR~\cite{chen2020simple} contrasts the two views of every box over the batch, without masks, with the InfoNCE
loss~\cite{oord2019representationlearningcontrastivepredictive} at temperature $0.1$, the default of the official
SimCLR code~\cite{chen2020simple}.
MAE reconstructs the native voxels of the masked cells, normalized per cell, through a decoder that evaluates the same
per-voxel B-spline basis as the embedding, so no voxel is resampled.
MAE leads on WMH at 3{,}000 iterations, but does not keep the lead.
Continued to 7{,}000 iterations, multi-grain LeJEPA improves (mean over WMH, Circle of Willis, MS lesions and IDH: 57.6,
then 58.2), while MAE falls on every task (57.0, then 52.3).

\begin{table*}[!htbp]
\centering
\scriptsize
\setlength{\tabcolsep}{5pt}
\caption{\textbf{Ablation of the pretraining loss.}
Each row is an encoder trained with the recipe of \oursB{} for 3{,}000 training iterations at 16\,mm, on the same views; only the loss changes.
All are read at 8\,mm by the linear probes of \cref{tab:abl}, on validation: Dice, IDH in AUROC.
\cref{tab:supp-loss-objective}: multi-grain LeJEPA against three other objectives.
\cref{tab:supp-loss-levels}: one level of the loss removed at a time; \underline{underlined}: the largest drop on each task, the
level that matters most for it.
\textbf{Bold}: best of each column.
CoW: Circle of Willis; MS: MS lesions.}
\label{tab:supp-loss}
\captionsetup[subtable]{position=top}
\begin{subtable}[t]{0.40\textwidth}
\centering
\caption{\textbf{Objective.}}
\label{tab:supp-loss-objective}
\begin{adjustbox}{max width=\linewidth}
\begin{tabular}{@{}lcccc@{}}
\toprule
 & WMH & CoW & MS & IDH \\
\midrule
\cellcolor{oursrow}\textcolor{oursblue}{Multi-grain LeJEPA} & \cellcolor{oursrow}47.6 & \cellcolor{oursrow}\textbf{61.3} &
\cellcolor{oursrow}\textbf{46.2} & \cellcolor{oursrow}\textbf{75.4} \\
I-JEPA (EMA teacher) & 43.9 & 56.6 & 40.1 & 70.5 \\
SimCLR & 45.7 & 57.6 & 44.5 & 63.6 \\
MAE (transposed kernel) & \textbf{50.0} & 60.3 & 45.3 & 72.2 \\
 & & & & \\
\bottomrule
\end{tabular}
\end{adjustbox}
\end{subtable}\hspace{28pt}%
\begin{subtable}[t]{0.32\textwidth}
\centering
\caption{\textbf{Levels}, one removed at a time.}
\label{tab:supp-loss-levels}
\begin{adjustbox}{max width=\linewidth}
\begin{tabular}{@{}lcccc@{}}
\toprule
 & WMH & CoW & MS & IDH \\
\midrule
\cellcolor{oursrow}\textcolor{oursblue}{All levels} & \cellcolor{oursrow}\textbf{47.6} & \cellcolor{oursrow}\textbf{61.3} &
\cellcolor{oursrow}\textbf{46.2} & \cellcolor{oursrow}75.4 \\
w/o view & 43.4 & 58.0 & 45.5 & \underline{68.9} \\
w/o cubes & 45.0 & \underline{52.0} & 44.2 & 72.6 \\
w/o volume & \underline{40.9} & 58.0 & \underline{41.1} & \textbf{75.6} \\
w/o session & 42.6 & 58.0 & 41.6 & 74.1 \\
\bottomrule
\end{tabular}
\end{adjustbox}
\end{subtable}
\end{table*}

\parhead{Does every level count?}
Yes: removing any one of the four levels lowers the Dice of the dense tasks (\cref{tab:supp-loss-levels}), and each level
matters most on the tasks that match its scale.
Without the cubes, Circle of Willis loses 9.3 Dice; without the volume level, WMH and MS lesions lose 6.7 and 5.1;
without the view level, IDH loses 6.5 AUROC.
The session level is never the largest drop: it pairs contrasts from the same session, which no task here tests
directly.

\parhead{Do the reading grain and the curve matter?}
The grain does; the curve changes Dice by at most 0.3 points.
On the nine volume-level probes of the brain, the score normalized between chance and the best model is 0.88 read
at 16\,mm, 0.92 at 8\,mm, 0.95 at 16 and 8\,mm together and 0.90 adding 4 and 2\,mm (\oursS{}).
Ordering the cells along raster, Morton or Hilbert curves changes the Dice of linear and MLP heads on WMH and
Circle of Willis by at most 0.3 points.

\FloatBarrier

\section{Selective fine reading}
\label{sec:supp-selective}

\parhead{Procedure.}
Nothing is trained or added.
On the fine-detail tasks (\cref{sec:supp-protocol}), each size of \ours{} keeps its frozen encoder and its head of
\cref{tab:dense} (maps at 16, 8, 4 and 2\,mm; \oursS{} on metastases has no 2\,mm map, as in the table).
Only the set of cells read at 4 and 2\,mm changes.
A 4\,mm cell that is not read takes the token of its 8\,mm parent, and a 2\,mm cell the token of its 4\,mm parent.
The cells are selected and read in four stages.
(i)~\emph{Coarse pass.} The whole scan is read at 16 and 8\,mm.
The head gives each 8\,mm cell an uncertainty: one minus the highest class probability, at its maximum over the cell.
(ii)~\emph{Sparse pass.} One 4\,mm cell in four along each axis (a 16\,mm lattice) is read in one sequence.
The seeds are the 8\,mm cells where the head, given these tokens, predicts foreground with probability above 0.5.
(iii)~\emph{Selection.} The budget $q$ is the share of 8\,mm cells selected.
It is spent in three rounds (one half, one quarter, one quarter).
The first round selects the seeds, then the most uncertain cells.
Each of the next two reads the selected cells at 4\,mm, applies the head again, and selects the neighbours of the cells
now predicted as foreground, then the most uncertain cells up to its share.
The tokens of these rounds are used only for the selection.
(iv)~\emph{Final pass.} All selected cells are read again at 4\,mm in one sequence, each run of cells along the
curve with 32 cells of context on each side.
The most uncertain half of them is then read at 2\,mm in the same way.
The head predicts once on the composed maps.
The threshold, the rounds, the lattice spacing, the half read at 2\,mm and the context are set by hand, not
tuned on validation.

\parhead{Cost and gain.}
The 8\,mm reading is the coarse pass alone; the dense reading also reads every cell at 4 and 2\,mm.
The cost of a selective reading is the number of tokens it computes at the four grains, sparse pass, selection rounds
and context included, divided by the tokens of the dense reading.
The 8\,mm reading alone costs 0.8 to 3\% (13\% for \oursS{ on metastases)}.
The share of the gain is $(S - S_8)/(S_\mathrm{dense} - S_8)$, where each $S$ is a mean over the test scans of
\cref{tab:dense}: 0 is the 8\,mm score and 1 the dense score.
Fetal landmarks, whose error is lower for better readings, use the same ratio, so values above 1 mean a lower error
than the dense reading.
\oursB{} is measured at 16 budgets on every task, with $q$ from 0.002 to 1; \oursS{} and \oursL{} at six,
$q \in \{0.02, 0.05, 0.1, 0.2, 0.4, 0.6\}$, so their curves are coarser.
Budgets that cost more than the dense reading are not shown.
The cost at 90\% of the gain is interpolated linearly in log tokens between measured budgets.

\begin{figure*}[!htbp]
\centering
\setlength{\tabcolsep}{0pt}
\includegraphics[width=\textwidth]{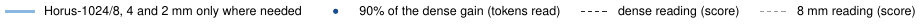}\\[1pt]
\begin{tabular}{ccccccc}
\includegraphics[width=0.1428\textwidth]{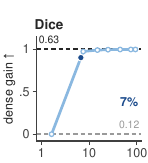} &
\includegraphics[width=0.1428\textwidth]{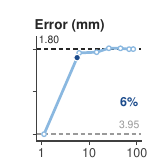} &
\includegraphics[width=0.1428\textwidth]{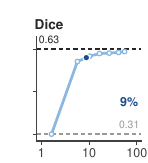} &
\includegraphics[width=0.1428\textwidth]{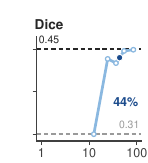} &
\includegraphics[width=0.1428\textwidth]{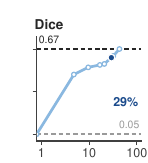} &
\includegraphics[width=0.1428\textwidth]{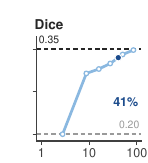} &
\includegraphics[width=0.1428\textwidth]{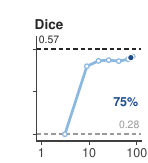} \\
\end{tabular}\\[4pt]
\includegraphics[width=\textwidth]{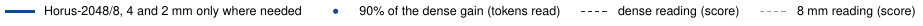}\\[1pt]
\begin{tabular}{ccccccc}
\includegraphics[width=0.1428\textwidth]{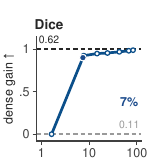} &
\includegraphics[width=0.1428\textwidth]{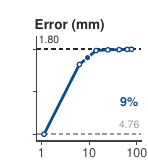} &
\includegraphics[width=0.1428\textwidth]{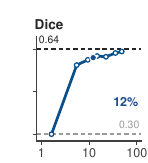} &
\includegraphics[width=0.1428\textwidth]{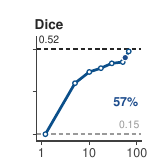} &
\includegraphics[width=0.1428\textwidth]{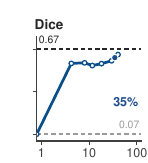} &
\includegraphics[width=0.1428\textwidth]{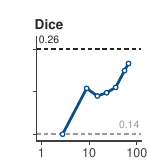} &
\includegraphics[width=0.1428\textwidth]{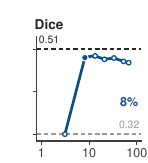} \\
{\footnotesize Circle of Willis} & {\footnotesize Fetal landmarks} & {\footnotesize MS lesions} & {\footnotesize Metastases} & {\footnotesize VS + cochlea} & {\footnotesize Prostate lesion} & {\footnotesize WMH}
\end{tabular}
\caption{\textbf{Selective fine reading for \oursS{} (top) and \oursL{} (bottom),} the other two sizes of
\cref{fig:selective}, each frozen, with its own head of \cref{tab:dense}.
Horizontal: tokens read, in \% of the dense reading (log scale), the tokens computed for the selection included.
Vertical: share of the gain of the dense reading (whole scan read down to 2\,mm) over the 8\,mm one (whole scan read
down to 8\,mm).
Dashed: the dense and 8\,mm readings with their test scores (Dice; fetal landmarks: radial error in mm).
Filled dot and percentage: tokens needed for 90\% of the gain; \oursL{} never reaches it on prostate lesion.
Each size is measured at six budgets, against 16 for \oursB{}, so the curves are coarser.}
\label{fig:supp-selective}
\end{figure*}

\parhead{Results.}
Circle of Willis, fetal landmarks and MS lesions reach 90\% of the gain at 4 to 12\% of the tokens for every size
(\cref{fig:supp-selective,tab:supp-selective}).
VS + cochlea and metastases recover 70 to 82\% at a tenth of the tokens, prostate lesion 52 to 73\%.
Three cases do not follow the rest.
On WMH, \oursL{} reaches 91\% of the gain at 8\% of the tokens, then falls as the budget grows, to 84\% at 67\%.
The decrease holds on all 220 test scans, and its cause is not known.
On prostate lesion, \oursB{} falls from 69\% of the gain at 5\% of the tokens to 34\% at 14\%, then reaches 90\% at
53\%: the first cells re-read add false positives inside the re-read region (16 test scans).
\oursL{} never reaches 90\% (\emph{never} in \cref{tab:supp-selective}).
On metastases, \oursS{} has no 2\,mm map, so its dense reading is about 18 times cheaper and its 8\,mm reading
alone already costs 13\% of it; the table has no entry at 10\% (--).

\begin{table}[!htbp]
\centering
\scriptsize
\setlength{\tabcolsep}{3pt}
\caption{\textbf{Selective fine reading, every size and task.}
Frozen encoder and head of \cref{tab:dense}; only the set of cells read at 4 and 2\,mm changes.
Scores on the $n$ test scans: Dice, except fetal landmarks (radial error in mm, $\downarrow$).
8\,mm, Dense: the whole scan read down to 8\,mm and down to 2\,mm.
@10\%, @30\%: share of the gain from 8\,mm to Dense recovered with 10\% and 30\% of the tokens of Dense, the tokens
computed for the selection included; above 1: better than Dense.
90\% at: tokens needed for 90\% of that gain.
--: \oursS{} has no 2\,mm map on metastases, so its 8\,mm reading alone already costs 13\% of its dense reading.
never: 90\% is not reached at any measured budget.
CoW: Circle of Willis; Fetal: fetal landmarks; MS: MS lesions; Mets: metastases; VS: VS + cochlea; Lesion: prostate
lesion.}
\label{tab:supp-selective}
\begin{adjustbox}{max width=\linewidth}
\begin{tabular}{@{}llcccccc@{}}
\toprule
Size & Task & $n$ & 8\,mm & Dense & @10\% & @30\% & 90\% at \\
\midrule
\multirow{7}{*}{\oursS{}} & CoW & 25 & 0.118 & 0.627 & 0.98 & 0.99 & 7\% \\
 & Fetal$\downarrow$ & 60 & 3.95 & 1.80 & 0.96 & 1.01 & 6\% \\
 & MS & 22 & 0.312 & 0.635 & 0.91 & 0.96 & 9\% \\
 & Mets & 86 & 0.314 & 0.451 & -- & 0.86 & 44\% \\
 & VS & 21 & 0.049 & 0.670 & 0.79 & 0.91 & 29\% \\
 & Lesion & 16 & 0.204 & 0.350 & 0.73 & 0.85 & 41\% \\
 & WMH & 220 & 0.275 & 0.567 & 0.81 & 0.87 & 75\% \\
\midrule
\multirow{7}{*}{\oursB{}} & CoW & 25 & 0.116 & 0.632 & 0.97 & 0.99 & 4\% \\
 & Fetal$\downarrow$ & 60 & 4.97 & 1.80 & 0.99 & 1.02 & 5\% \\
 & MS & 22 & 0.320 & 0.641 & 0.93 & 0.94 & 5\% \\
 & Mets & 86 & 0.196 & 0.523 & 0.79 & 0.83 & 39\% \\
 & VS & 21 & 0.060 & 0.782 & 0.70 & 0.82 & 47\% \\
 & Lesion & 16 & 0.087 & 0.241 & 0.57 & 0.64 & 53\% \\
 & WMH & 220 & 0.236 & 0.586 & 0.49 & 0.86 & 60\% \\
\midrule
\multirow{7}{*}{\oursL{}} & CoW & 25 & 0.108 & 0.617 & 0.93 & 0.96 & 7\% \\
 & Fetal$\downarrow$ & 60 & 4.76 & 1.80 & 0.92 & 0.99 & 9\% \\
 & MS & 22 & 0.295 & 0.638 & 0.88 & 0.94 & 12\% \\
 & Mets & 86 & 0.145 & 0.517 & 0.73 & 0.83 & 57\% \\
 & VS & 21 & 0.071 & 0.675 & 0.82 & 0.87 & 35\% \\
 & Lesion & 16 & 0.143 & 0.255 & 0.52 & 0.52 & never \\
 & WMH & 220 & 0.323 & 0.513 & 0.91 & 0.89 & 8\% \\
\bottomrule
\end{tabular}
\end{adjustbox}
\end{table}

\FloatBarrier

\end{document}